\documentclass[letterpaper, conference]{IEEEtran}
\usepackage{cite}
\usepackage{graphicx}
\usepackage{xcolor}
\usepackage{amsmath,amssymb,amsthm}
\usepackage{mathtools}
\usepackage{bm}
\usepackage{dsfont}
\usepackage{float}
\usepackage{accents}
\usepackage{standalone}
\usepackage{microtype}
\usepackage{tikz}
\usepackage{pgfplots}
\usepackage{placeins}
\usepackage{siunitx}
\usepackage[capitalize]{cleveref}
\usepackage{csquotes}
\usepackage{algorithm}
\usepackage[noend]{algpseudocode}

\usetikzlibrary{positioning,calc}
\pgfplotsset{compat=newest}
\usepgfplotslibrary{fillbetween,groupplots}

\newcommand{\<}{\negmedspace{}}

\renewcommand{\Pr}{\operatorname{Pr}}

\newcommand{\mc}{\mathcal}
\DeclareMathOperator{\E}{\mathbb{E}}
\DeclareMathOperator{\1}{\mathds{1}}

\DeclareMathOperator{\Var}{Var}
\DeclarePairedDelimiter{\abs}{\lvert}{\rvert}
\DeclarePairedDelimiter{\norm}{\lVert}{\rVert}

\DeclareMathOperator*{\argmin}{arg\,min}
\renewcommand{\algorithmicrequire}{\textbf{Input:}}
\renewcommand{\algorithmicensure}{\textbf{Output:}}

\newtheorem{theorem}{Theorem}
\newtheorem{lemma}[theorem]{Lemma}
\newtheorem{proposition}[theorem]{Proposition}
\newtheorem{corollary}[theorem]{Corollary}

\begin{document}
\bstctlcite{IEEEexample:BSTcontrol}
\title{Polar-Coded Importance Sampling for Scalable Approximate Channel Simulation}

\author{
    \IEEEauthorblockN{Joseph Rowan and Ashish J.\ Khisti}
    \IEEEauthorblockA{Department of Electrical and Computer Engineering, University of Toronto, Toronto, Canada\\
    Email: joseph.rowan@mail.utoronto.ca, akhisti@ece.utoronto.ca}
}

\maketitle

\begin{abstract}
We propose a scheme for the approximate simulation of a memoryless channel at long blocklengths via importance resampling and source polarization.
By decoupling the dimension of importance sampling from the blocklength $N$, our method avoids the tension between coding rate and computational efficiency seen in existing importance sampling-based schemes.
For a channel $P_{Y \mid X}$ with iid inputs from a source distribution $P_X$, the asymptotically achievable rate of our scheme as first $N$ and then the number of importance samples grows is the mutual information $I(X;Y)$. 
We show that under bounded importance weights, the total number of samples needed to control the expected coordinate-wise total variation distance from the true channel is linear in $N$, and polynomial in $N$ if the joint distance is considered instead.
Numerical results on AWGN channels demonstrate that our approach outperforms standard importance sampling-based channel simulation in terms of the tradeoff between rate and approximation accuracy for a given sample count.

\end{abstract}

\begin{IEEEkeywords}
    Channel simulation, polarization, importance sampling.
\end{IEEEkeywords}

\section{Introduction}\label{sec:intro}
Channel simulation concerns the problem of generating samples from a conditional distribution $P_{Y \mid X}$, referred to as the channel, using noiseless communication between an encoder and a decoder.
The encoder observes a source $X$ and sends a message $M$ to the decoder, which is tasked with generating an output $Y \sim P_{Y \mid X}(\cdot \mid X)$.
We focus on the case where the source distribution $P_X$ is known, and the goal is therefore to make the expected bit-length of the message, $\E[\ell(M)]$, as small as possible.
The encoder and decoder share unlimited common randomness $W$, which is independent of $X$.

Recently, channel simulation has attracted interest as a component of machine learning systems, where it is sometimes referred to as \emph{relative entropy coding} \cite{flamich2026}.
Among other applications, it has been adopted for  neural lossy compression \cite{flamich2020,guo2023}, including recent methods based on diffusion models \cite{theis2022b,vonderfecht2025}, and differential privacy \cite{liu2024,shah2022}.

In the asymptotic setting, where $N$ independent uses of $P_{Y \mid X}$ are to be simulated with iid inputs $X_1, X_2, \ldots$ from $P_X$ and $N \to \infty$, the achievable rate of channel simulation with unlimited common randomness is $I(X;Y)$ \cite{bennett2002,cuff2008}.
For one-shot channel simulation, the \emph{strong functional representation lemma} \cite{li2018} shows that $\E[\ell(M)] \leq I(X;Y) + \log(I(X;Y) + 1) + 5$ is achievable; this bound was later refined in \cite{li2021,li2025,li2026}.
However, the expected sample complexity of any exact sampling-based scheme with a target distribution $P$ and iid proposals from another distribution $Q$, which includes the Poisson functional representation (PFR) used in \cite{li2018}, is at least exponential in $D_{\mathrm{KL}}(P \Vert Q)$ \cite{liu2018,li2024}.
Moreover, the number of proposals is random and in general unbounded.

In applications of channel simulation including machine learning, where exactness may not be necessary, approximate methods which use a fixed proposal count are attractive alternatives.
Importance resampling from a pool of $S$ samples, paired with one-shot variable- \cite{theis2022a,phan2024} or fixed-length \cite{havasi2019} coding to transmit the selected index, is one simple construction which offers finite-$S$ guarantees on the total variation (TV) distance between the approximate output distribution and the true channel.
We name such approaches \emph{one-shot importance sampling}.
To obtain meaningful accuracy guarantees from importance resampling, the sample count is again typically required to be at least $2^{D_{\mathrm{KL}}(P \Vert Q)}$ \cite{theis2022a}.
For channel simulation, we take $P = P_{Y \mid X}(\cdot \mid X)$ and $Q = P_Y$, the $Y$-marginal of $P_X P_{Y \mid X}$.
The number of importance samples is usually chosen to satisfy $\log S \geq \E[D_{\mathrm{KL}}(P_{Y \mid X}(\cdot \mid X) \Vert P_Y)] = I(X;Y)$ \cite{li2024}.
Since $I(X^N;Y^N) = N I(X;Y)$ in the iid setting, applying one-shot importance sampling jointly to $N$ channel uses demands a sample count which is exponential in $N$.
A common strategy is to split the blocklength into shorter chunks and simulate each chunk separately \cite{havasi2019,flamich2020}.
However, each chunk must then pay its own one-shot coding overhead, introducing a tension between computational efficiency and rate \cite{theis2022a}.

Recent work has turned to structured codes to make channel simulation efficient at long blocklengths, aiming to bring the practical rate closer to $I(X;Y)$ with low computational complexity.
In particular, simulation schemes based on polar and other linear codes have been introduced for binary-output channels \cite{sriramu2024,ozyilkan2026}, additive exchangeable noise channels \cite{zhao2026a}, and channels with finite input alphabets \cite{zhao2026b,rowan2026}.
While these schemes achieve exact simulation by exploiting certain assumptions about the channels involved, we take a different approach and examine how importance sampling can be combined with structured codes to develop a general-purpose and scalable approximate algorithm.
To this end we consider \emph{polar-coded importance sampling}, the key advantage of which is to decouple the dimension of importance sampling from the coding blocklength.
Rather than sampling a block of channel uses and communicating a single index using a one-shot code, we perform importance resampling independently at each coordinate to generate a sequence of $N$ indices.
These indices are then communicated jointly using an approach based on polar and multilevel coding.

The rest of the paper is organized as follows.
\Cref{sec:polar_coded_is} develops the polar-coded importance sampling algorithm.
\Cref{sec:accuracy_rate_analysis} provides theoretical analysis of the approximation accuracy and asymptotically achievable rate, while \cref{sec:experiments} presents numerical results.

\section{Problem Setting}
We consider the simulation of a memoryless channel $P_{Y \mid X}$ with iid inputs from a known source distribution $P_X$.
When the blocklength is $N$, we write $X^N \sim P_X^{\otimes N}$ and $P_{Y^N \mid X^N} = P_{Y \mid X}^{\otimes N}$.
The channel's input space is $\mc{X}$ and its output space is $\mc{Y}$, and $P_{Y \mid X}(\cdot \mid x)$ defines a probability measure on the output space for $P_X$-almost every $x$.
To simplify the exposition, we assume probability measures are absolutely continuous with respect to a $\sigma$-finite reference measure $\theta$ on the appropriate space and work in terms of the density or mass function $p(u) = (dP / d\theta) (u)$ for a measure $P$.
Throughout the paper, $\log$ indicates the base-2 logarithm, $\ln$ the natural logarithm and $[n] = \{ 1, \ldots, n \}$.
Information quantities and divergences are base-2.
For all channels considered in the paper, we assume $I(X;Y) < \infty$.

\section{Polar-Coded Importance Sampling}\label{sec:polar_coded_is}
We now describe the main algorithm for polar-coded importance sampling, first recalling the importance resampling procedure for a single output \cite{havasi2019,theis2022a,phan2024}, then building to the overall construction via multilevel decomposition and a $q$-ary polar-coded channel simulator.

\subsection{Approximate Simulation via Importance Resampling}\label{sec:is_intro}
Let the importance samples be $U^S$, drawn iid from $P_Y$ as part of the common randomness shared between the encoder and decoder.
On $[S]$, define the resampling index probabilities
\begin{IEEEeqnarray}{c}
    P_{K \mid X, U^S}(k \mid x, u^S) = \begin{cases}
        w(u_k \mid x) / w_{\Sigma}, & w_{\Sigma} > 0 \\
        1 / S, & w_{\Sigma} = 0
    \end{cases} \IEEEeqnarraynumspace \label{eqn:index_distribution}
\end{IEEEeqnarray}
where $w_{\Sigma} = \sum_{j=1}^{S} w(u_j \mid x)$ and $w(u \mid x) = p_{Y \mid X}(u \mid x) / p_Y(u)$.
When the sum of the weights is zero, \eqref{eqn:index_distribution} falls back to a uniform distribution.
Given $X$, to generate a sample approximately following $P_{Y \mid X}(\cdot \mid X)$ using importance resampling, we sample an index $K \sim P_{K \mid X, U^S}(\cdot \mid X, U^S)$.
This index is encoded and communicated to the decoder, which in turn returns the approximate output $\tilde{Y} = U_K$.

\subsection{Multi-Shot Coding and Multilevel Decomposition}\label{sec:multilevel}
To simulate $N$ uses of $P_{Y \mid X}$, polar-coded importance sampling performs the resampling operation independently at each coordinate.
In contrast, a direct application of the one-shot schemes in \cite{havasi2019,theis2022a,phan2024} to the product channel would use  $P_{Y^N \mid X^N}(\cdot \mid X^N)$ as the target distribution and $P_Y^{\otimes N}$ as the proposal distribution, then select a single index $K$ into a pool of $N$-dimensional proposals.

Instead, we sample $N$ sequences of $S$ proposals iid from $P_Y$ using shared randomness.
These proposals are denoted $U_i^S$ at coordinate $i$, and $U^{SN}$ refers to all proposals together.
For each $i$, an index is sampled independently following $P_{K \mid X, U^S}(\cdot \mid X_i, U_i^S)$.
The sequence $K^N$ then has the conditional distribution $P_{K^N \mid X^N, U^{SN}}(k^N \mid x^N, u^{SN}) = \prod_{i=1}^{N} P_{K \mid X, U^S}(k_i \mid x_i, u_i^S)$.
This reduces the problem to simulating $N$ uses of the channel $P_{K \mid X, U^S}$ with iid inputs $\{ (X_i, U_i^S) \}_{i \in [N]}$, where $(X_i, U_i^S) \sim P_X \times P_Y^{\otimes S}$, and discrete outputs $K^N \in [S]^N$.

Applying polarization directly on an $S$-ary alphabet may be impractical, especially if $S$ is large.
Therefore, we reduce the simulation of $P_{K \mid X, U^S}$ to a succession of $q$-ary problems, where $S = q^m$ for some integer $m \geq 1$.
Following the principle of multilevel channel codes \cite{wachsmann1999}, $K$ is split into $m$ symbols $B^m \in [q]^m$.
By constructing probabilities for $B_1, \ldots, B_m$ conditioned on the previous symbols, $B^m$ can be sampled iteratively and $K$ recovered afterwards.
A similar approach, limited to binary decomposition, was considered in \cite{rowan2026}.

Formally, let $\Psi : [q]^m \to [S]$ be a bijection mapping a sequence $b^m$ to a sample index such that $\Psi(b^m) = 1 + \sum_{j=1}^{m} q^{j-1} (b_j - 1)$.
Then, $K = \Psi(B^m)$.
For a prefix $b^j$, define the subset $\mc{A}(b^j) = \{ a^m \in [q]^m : a^j = b^j \}$.
Its probability is
\begin{IEEEeqnarray}{c}
    P_{B^j \mid X, U^S}(b^j \mid x, u^S) = \sum_{k \in \Psi(\mc{A}(b^j))} P_{K \mid X, U^S}(k \mid x, u^S). \IEEEeqnarraynumspace \label{eqn:prefix_prob}
\end{IEEEeqnarray}
To find the probability of $b_j$ after seeing $b^{j-1}$, the probability of $b^j$ is divided by that of $b^{j-1}$; the empty prefix $b^0$ is taken to have probability one.
Each of the $m$ levels defines a $q$-ary output channel $P_{B_j \mid B^{j-1}, X, U^S}$, and these channels can be simulated iteratively using \cref{alg:polar_sim}, which we present next.

\begin{algorithm}[tb]
\caption{$q$-ary Polar-Coded Channel Simulation}\label{alg:polar_sim}
\begin{algorithmic}
\Function{Encode}{$t^N, \mathfrak{G}, \mathtt{enc}$}
    \State \algorithmicrequire{} $t^N$, PRNG $\mathfrak{G}$, lossless encoder $\mathtt{enc}$.
    \State \algorithmicensure{} Message $M$.
    \State Generate $E_{ij} \overset{\mathrm{iid}}{\sim} \operatorname{Exp}(1)$, $i \in [N]$, $j \in [q]$ using $\mathfrak{G}$.
    \For{$i = 1, \ldots, N$}
        \State $p_{ij} \gets \Pr[Z_i = \Phi(j) \mid Z^{i-1} = z^{i-1}, T^N = t^N]$
        \State $z_i \gets \Phi(\argmin_{1 \leq j \leq q, p_{ij} > 0} E_{ij} / p_{ij})$
        \State $\tilde{z}_i \gets \Phi(\argmin_{1 \leq j \leq q} E_{ij})$
        \State $\Delta_i \gets z_i - \tilde{z}_i$
    \EndFor
    \State $M \gets \mathtt{enc}(\Delta^N)$
    \State \Return $M$
\EndFunction
\vspace{1ex}
\Function{Decode}{$M, \mathfrak{G}, \mathtt{dec}$}
    \State \algorithmicrequire{} Message $M$, PRNG $\mathfrak{G}$, lossless decoder $\mathtt{dec}$.
    \State \algorithmicensure{} $v^N \in \mathbb{F}_q^N$.
    \State Generate $E_{ij} \overset{\mathrm{iid}}{\sim} \operatorname{Exp}(1)$, $i \in [N]$, $j \in [q]$ using $\mathfrak{G}$.
    \State $\Delta^N \gets \mathtt{dec}(M)$
    \For{$i = 1, \ldots, N$}
        \State $\tilde{z}_i \gets \Phi(\argmin_{1 \leq j \leq q} E_{ij})$
        \State $z_i \gets \Delta_i + \tilde{z}_i$
        \EndFor
    \State $v^N \gets z^N G^{\otimes n}$
    \State \Return $v^N$
\EndFunction
\end{algorithmic}
\end{algorithm}

\subsection{Polar-Coded Simulation of a $q$-ary Output Channel}\label{sec:polar_sim}
The purpose of \cref{alg:polar_sim} is to exactly simulate $N$ uses of a channel $P_{V \mid T}$ with input $T \in \mc{T}$ and output $V \in \mathbb{F}_q$, where $q$ is a prime power.
Similar to PolarSim \cite{sriramu2024,ozyilkan2026}, it does this by applying source polarization \cite{arikan2010,mori2014} to independent draws $(V_1, T_1), (V_2, T_2), \ldots$ of $(V, T) \sim P_T P_{V \mid Y}$ to create the transformed variables $Z^N$.
The encoder samples $Z^N$ sequentially using exponential races, and the same exponential rvs $E_{ij}$ are used to generate correlated guesses at the decoder.
The message $M$ then encodes the disagreement sequence $\Delta^N$ which allows the decoder to correct its guesses.
As $N$ becomes large, the conditional entropies $H(Z_i \mid Z^{i-1}, T^N)$ polarize; the disagreement probability becomes small at high-entropy positions, requiring little communication, while corrections concentrate at the low-entropy ones.
In both cases, the overhead of the correction scheme becomes small.

The original and transformed variables are related by $V^N = Z^N G^{\otimes n}$, where $G \in \mathbb{F}_q^{\ell \times \ell}$ is a polarizing kernel.
We refer to \cite{mori2014} for a discussion of which invertible matrices give rise to polarization and can therefore be used in our scheme.
The polar blocklength is consequently $N = \ell^n$ for an integer $n \geq 1$, and $G^{\otimes n}$ denotes the $n$-fold Kronecker product of $G$.
In \cref{alg:polar_sim}, $\mathtt{enc}, \mathtt{dec}$ form a lossless encoder-decoder pair and $\mathfrak{G}$ is the shared pseudorandom generator (PRNG) implementing the common randomness.
We let the elements of $\mathbb{F}_q$ be identified with the integers $[q]$ via a bijection $\Phi : [q] \to \mathbb{F}_q$.
When applied to vectors, $\Phi$ acts component-wise.

Note that the guess $\tilde{z}_i$ used by the decoder in \cref{alg:polar_sim} is uniform, which is computationally attractive but not optimal in general.
In principle, the decoder could construct a more informative prior conditioned on the shared importance samples, $\Pr[Z_i = \Phi(j) \mid Z^{i-1} = z^{i-1}, U^{SN} = u^{SN}]$.
However, computing this prior would involve marginalizing over $X$ in \eqref{eqn:index_distribution}, which may be intractable for general $P_X$.
\Cref{sec:accuracy_rate_analysis} shows that due to the exchangeability of the importance samples, the uniform guess is enough to prove the desired achievable rate.

We now establish a correctness guarantee for the $q$-ary channel simulator.

\begin{proposition}\label[proposition]{prop:correctness}
\Cref{alg:polar_sim} simulates the channel $P_{V \mid T}$ exactly, in the sense that given inputs $t^N$, the output $v^N$ is a draw from $P_{V^N \mid T^N}(\cdot \mid t^N) = \prod_{i=1}^{N} P_{V \mid T}(\cdot \mid t_i)$.
\end{proposition}
\begin{IEEEproof}
For each $i \in [N]$, the exponential race used at the encoder in \cref{alg:polar_sim} ensures that $z_i$ is sampled from $P_{Z_i \mid Z^{i-1}, T^N}(\cdot \mid z^{i-1}, t^N)$, and thus $z^N$ is a draw from $P_{Z^N \mid T^N}(\cdot \mid t^N)$.
By construction, the decoder recovers $z^N$ exactly.
Recall that $V^N$ and $Z^N$ are related by $V^N = Z^N G^{\otimes n}$, which is a bijection as $G$ is invertible.
Since the decoder directly computes $v^N = z^N G^{\otimes n}$, it follows immediately that $v^N$ is a draw from $P_{V^N \mid T^N}(\cdot \mid t^N)$.
\end{IEEEproof}

The following lemma establishes the asymptotically achievable rate of \cref{alg:polar_sim}.
The main ingredients of the proof, which can be found in \cref{sec:one_level_rate_proof}, are source polarization and a bound on the disagreement probability of coupled exponential races from \cite{daliri2025}.

\begin{lemma}\label[lemma]{lem:one_level_rate}
Let $H_i = H(Z_i \mid Z^{i-1}, T^N)$.
If $G$ is a polarizing transform such that
\begin{IEEEeqnarray}{c}
    \lim_{N \to \infty} \frac{1}{N} \abs{\{ i \in [N] : H_i \in [\varepsilon, \log q - \varepsilon] \}} = 0 \IEEEeqnarraynumspace \label{eqn:polarization}
\end{IEEEeqnarray}
for all $\varepsilon \in (0, 1/2 \log q)$, then there is a choice of $\mathtt{enc}$, $\mathtt{dec}$ such that the per-symbol rate of \cref{alg:polar_sim} satisfies
\begin{IEEEeqnarray}{c}
    \limsup_{N \to \infty} \frac{\E[\ell(M)]}{N} \leq \log q - H(V \mid T).
\end{IEEEeqnarray}
\end{lemma}

\subsection{Overall Construction}\label{sec:overall_construction}
Suppose $X^N = x^N$ and $U^{SN} = u^{SN}$.
Using \eqref{eqn:index_distribution}, the encoder finds the probabilities $P_{K \mid X, U^S}(k \mid x_i, u_i^S)$ for all $i \in [N]$ and $k \in [S]$, which define the index channel.
\Cref{alg:polar_sim} can then be used to simulate this channel level-by-level.
At level $j \in [m]$, let $V_j = \Phi(B_j)$. 
The multilevel conditional probabilities developed in \cref{sec:multilevel} define a channel $P_{V_j \mid V^{j-1}, X, U^S}$ with input $T_j = (V^{j-1}, X, U^S)$ and output $V_j \in \mathbb{F}_q$.
Invoking \cref{alg:polar_sim} with input $t_j^N = \{ (v_i^{j-1}, x_i, u_i^S) \}_{i \in [N]}$ produces the message $M_j$ and $v_j^N$.
Here, $v_j^N$ denotes all $N$ outputs at level $j$, while $v_i^{j-1}$ is the previously recovered prefix at coordinate $i$.
Since the recovered symbols are available to both parties, they can be used as part of the next level's input.
The exponential rvs used at different levels must be independent, which can be achieved in practice by advancing the shared PRNG.

After all levels are completed, the decoder constructs the index sequence $k^N$ with $k_i = \Psi(\Phi^{-1}(v_i^m))$.
It finally returns the approximate outputs $\tilde{y}^N$, where $\tilde{y}_i = u_{i, k_i}$.
These outputs follow the distribution induced by standard importance resampling performed independently at each coordinate, as \cref{prop:joint_correctness} shows.

\begin{proposition}\label[proposition]{prop:joint_correctness}
When $X^N = x^N$ and $U^{SN} = u^{SN}$, the $m$-level algorithm produces an index sequence following the distribution $P_{K^N \mid X^N, U^{SN}}(\cdot \mid x^N, u^{SN}) = \prod_{i=1}^{N} P_{K \mid X, U^S}(\cdot \mid x_i, u_i^S)$.
That is, each index is independent and sampled according to the usual resampling distribution defined in \eqref{eqn:index_distribution}.
\end{proposition}
\begin{IEEEproof}
Using \cref{prop:correctness}, the multilevel construction and the chain rule, the collection of symbols $v^{mN}$ is sampled from $\prod_{j=1}^{m} \allowbreak \prod_{i=1}^{N} P_{V_j \mid V^{j-1}, X, U^S}(\cdot \mid v_i^{j-1}, x_i, u_i^S) = \prod_{i=1}^{N} P_{V^m \mid X, U^S}(\cdot \mid x_i, u_i^S)$.
Recall that $K$ and $V^m$ are related by $K = \Psi(\Phi^{-1}(V^m))$, where $\Psi$ and $\Phi$ are bijections.
The index sequence produced by the decoder has  $k_i = \Psi(\Phi^{-1}(v_i^m))$, and consequently follows the correct distribution, namely $\prod_{i=1}^{N} P_{K \mid X, U^S}(\cdot \mid x_i, u_i^S)$.
\end{IEEEproof}

\section{Accuracy and Rate Analysis of Polar-Coded Importance Sampling}\label{sec:accuracy_rate_analysis}
By \cref{prop:joint_correctness}, the approximation accuracy of our approach is determined entirely by the number of samples $S$ and the properties of standard importance resampling, while the polar-coded construction in \cref{sec:polar_coded_is} affects the rate.

\subsection{Approximation Accuracy}
We first establish guarantees on the approximation error and compare with one-shot importance sampling directly on $P_{Y^N \mid X^N}$, which we call \emph{joint importance sampling.}
The analysis builds from the following basic results for when a single use of $P_{Y \mid X}$ is simulated using $S$ proposals as described in \cref{sec:is_intro}.
As a metric, we use the expected TV distance, which we write as $\bar{D} = \E[D(X)]$, $D(X) = D_{\mathrm{TV}}(P_{Y \mid X}(\cdot \mid X), P_{\tilde{Y} \mid X}(\cdot \mid X))$.

\begin{theorem}[cf.\ Lemma~D.1 in \cite{theis2022a}]\label{thm:output_dist_single}
Suppose $S = 2^{I(X;Y) + t}$ for some $t \geq 0$.
Then, $\bar{D} \leq 4 \varepsilon$, where
\begin{IEEEeqnarray}{c}
    \varepsilon = \bigl( 2^{-t/4} + 2 \sqrt{\Pr[\iota_{X;Y}(X;Y) > I(X;Y) + t/2]} \bigr)^{1/2} \IEEEeqnarraynumspace \label{eqn:output_dist_single}
\end{IEEEeqnarray}
and $\iota_{X;Y}(X;Y)$ is the information density.
\end{theorem}

The proof in \cref{sec:output_dist_single_proof} adapts the importance sampling analysis in \cite{chatterjee2018} to bound $\bar{D}$.
However, the bound in \eqref{eqn:output_dist_single} depends on how $\iota_{X;Y}(X;Y)$ fluctuates.
Under the stronger assumption of bounded importance weights, we can obtain the following simplified result, which we prove in \cref{sec:output_dist_single_bounded_proof} by applying Hoeffding's inequality to the positive part of the information density as in \cite{theis2022a}.

\begin{corollary}[cf.\ Corollary~3.2 in \cite{theis2022a}]\label[corollary]{corr:output_dist_single_bounded}
Suppose $S = 2^{{I(X;Y) + t}}$ and $t \geq 2 c$, with $c = (e \ln 2)^{-1}$.
Further assume that $p_{Y \mid X}(y \mid x) / p_Y(y) \leq \omega$ for $(P_X \times P_Y)$-almost every $x$, $y$, where $1 < \omega < \infty$.
Let $\Omega = \log \omega$.
Then, $\bar{D} \leq 4 \varepsilon$, where
\begin{IEEEeqnarray}{c}
    \varepsilon \leq 2^{-t/8} + \sqrt{2} \exp\biggl( -\frac{(t/2 - c)^2}{2\Omega^2} \biggr).
\end{IEEEeqnarray}
\end{corollary}

It immediately follows from \cref{prop:joint_correctness} that for fixed $S$, the polar-coded importance sampling algorithm offers the guarantees of \cref{thm:output_dist_single,corr:output_dist_single_bounded} marginally at each coordinate.
If this is sufficient, the total number of samples $SN$ can then grow only linearly with $N$.

A more difficult task is to control the joint TV distance over $N$ channel uses, denoted $\bar{D}_N = \E[D_N(X^N)]$, $D_N(X^N) = D_{\mathrm{TV}}(P_{Y^N \mid X^N}(\cdot \mid X^N), P_{\tilde{Y}^N \mid X^N}(\cdot \mid X^N))$, which was introduced as a metric for approximate simulation in \cite{cuff2013}.
This admits a natural comparison with joint importance sampling.
To apply joint importance sampling on $P_{Y^N \mid X^N}$, the resampling procedure from \cref{sec:is_intro} is followed with proposals $\{ U_j^N \}_{j \in [S]}$ iid from $P_Y^{\otimes N}$ and $w(u^N \mid x^N) = \prod_{i=1}^{N} p_{Y \mid X}(u_i \mid x_i) / p_Y(u_i)$.
Here $S$ is the number of $N$-dimensional proposals for the block, so the procedure may be thought of as generating $SN$ samples from $P_Y$.
By \cref{thm:output_dist_single} and under the boundedness assumption of \cref{corr:output_dist_single_bounded}, to achieve $\bar{D}_N \leq \eta$ it suffices to use $S = 2^{NI(X;Y) + t}$ vector proposals where $t \geq 2 N c$ is such that 
\begin{IEEEeqnarray}{c}
    4 \biggl( 2^{-t/8} + \sqrt{2} \exp\biggl( -\frac{(t/2 - N c)^2}{2N \Omega^2} \biggr) \biggr) \leq \eta. \label{eqn:joint_is_achievability}
\end{IEEEeqnarray}
To obtain \eqref{eqn:joint_is_achievability}, Hoeffding's inequality is applied to the sum of the positive parts of the individual information densities, which upper bounds the positive part of the joint information density.

The sample count used in \eqref{eqn:joint_is_achievability} is exponential in $N$.
Now let $S_N$ be the number of vector proposals when the blocklength is $N$.
We show that if $S_N = O(2^{NR})$ for some $R < I(X;Y)$, the expected TV distance of joint importance sampling approaches 1 as $N$ increases.
In view of related sample complexity results, e.g.\ \cite{agustsson2020,flamich2024}, this is not surprising.
The proof follows from the converse argument in \cite[Th.~1.2]{chatterjee2018} and is presented for completeness in \cref{sec:output_dist_converse_proof}.

\begin{theorem}\label{thm:output_dist_converse}
If $S_N \leq 2^{N (I(X;Y) - \delta)}$ for all sufficiently large $N$, for some $\delta \in (0, I(X;Y))$, then joint importance sampling has $\lim_{N \to \infty} \bar{D}_N = 1$.
\end{theorem}

In contrast, because polar-coded importance sampling operates independently at each coordinate, its approximate output distribution over the block can be written as $P_{\tilde{Y}^N \mid X^N} = P_{\tilde{Y} \mid X}^{\otimes N}$, which gives $\bar{D}_N \leq N \bar{D}$. 
To achieve the same guarantee of $\bar{D}_N \leq \eta$ given bounded importance weights it is then enough, by \cref{corr:output_dist_single_bounded}, to choose $S = 2^{I(X;Y) + t}$ where $t \geq 2 c$ satisfies
\begin{IEEEeqnarray}{c}
    4N \biggl( 2^{-t/8} + \sqrt{2} \exp\biggl( -\frac{(t/2 - c)^2}{2\Omega^2} \biggr) \biggr) \leq \eta.
\end{IEEEeqnarray}
Thus $t$ can grow as $O(\log N)$, and the total sample count at most polynomially in $N$, avoiding the exponential sample complexity of joint importance sampling for a fixed TV budget.

\subsection{Asymptotic Achievable Rate}
The strategy taken in this section is to first fix $S$ and establish the asymptotic rate of the full construction in \cref{sec:overall_construction}.
\Cref{thm:asymptotic_rate} shows this is at most $I(K; X, U^S)$.

\begin{theorem}\label{thm:asymptotic_rate}
For fixed $S$ and when $G$ is a polarizing transform as in \cref{lem:one_level_rate}, the rate of the $m$-level algorithm satisfies
\begin{IEEEeqnarray}{c}
    \limsup_{N \to \infty} \sum_{j=1}^{m} \frac{\E[\ell(M_j)]}{N} \leq I(K; X, U^S).
\end{IEEEeqnarray}
\end{theorem}
\begin{IEEEproof}
Applying \cref{lem:one_level_rate} at each level, we have
\begin{IEEEeqnarray}{rCl}
    \IEEEeqnarraymulticol{3}{l}{
        \limsup_{N \to \infty} \sum_{j=1}^{m} \frac{\E[\ell(M_j)]}{N}
    }\nonumber\\*\quad
    & \leq & \log S - \sum_{j=1}^{m} H(B_j \mid B^{j-1}, X, U^S) \\
    & = & \log S - H(B^m \mid X, U^S) \\
    & = & \log S - H(K \mid X, U^S).
\end{IEEEeqnarray}
Because the importance samples at each coordinate are iid and the selection probabilities in \eqref{eqn:index_distribution} only depend on the sample values and not on their indices, $K$ is marginally uniform and $\log S = H(K)$.
\end{IEEEproof}

We conclude our analysis by showing that as the number of importance samples grows large, $I(K; X, U^S)$ approaches $I(X;Y)$.
To do so, we utilize an auxiliary self-normalized estimator of the KL divergence, following \cite{phan2026}.

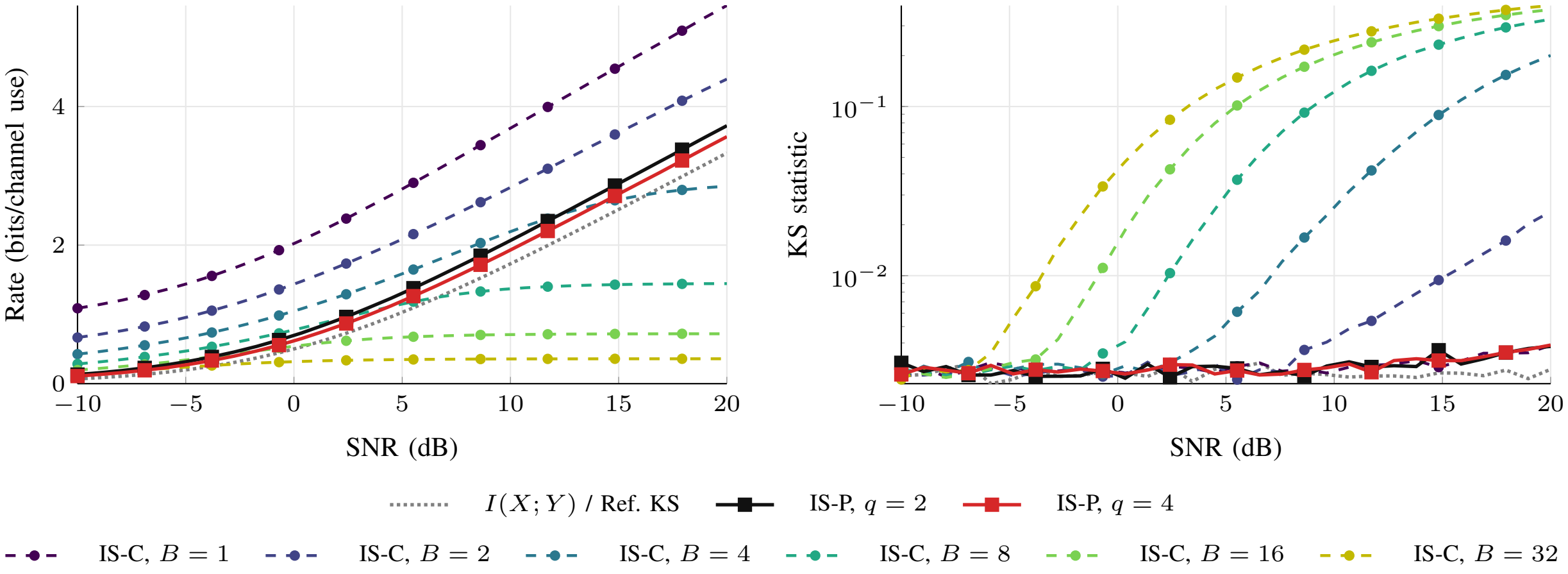
\begin{figure*}[t]
    \centering
    \begin{tikzpicture}
\definecolor{joint1}{HTML}{440154}
\definecolor{joint2}{HTML}{414487}
\definecolor{joint4}{HTML}{2A788E}
\definecolor{joint8}{HTML}{22A884}
\definecolor{joint16}{HTML}{7AD151}
\definecolor{joint32}{HTML}{C2B900}
\definecolor{polar2}{HTML}{111111}
\definecolor{polar4}{HTML}{D62728}

\pgfplotsset{
    main axis/.style={
        scale only axis,
        width=6.7cm,
        height=3.9cm,
        axis lines=left,
        axis line style={-},
        enlarge x limits=false,
        xmin=-10,
        xmax=20,
        xtick={-10,-5,0,5,10,15,20},
        tick label style={font=\fontsize{7}{8}\selectfont},
        label style={font=\fontsize{8}{9}\selectfont},
        tick align=inside,
        major tick length=2pt,
        minor tick length=1pt,
        grid=major,
        grid style={gray!18},
    },
    mutual information/.style={
        gray,
        densely dotted,
        line width=1pt,
        mark=none,
    },
    polar common/.style={
        solid,
        line width=1pt,
        mark=square*,
        mark size=1.6pt,
        mark repeat=3,
    },
    polar binary/.style={
        polar common,
        polar2,
    },
    polar quaternary/.style={
        polar common,
        polar4,
    },
    joint common/.style={
        dashed,
        line width=0.85pt,
        mark=*,
        mark size=1.1pt,
        mark repeat=3,
        mark options={solid}
    },
    joint B1/.style={joint common,joint1},
    joint B2/.style={joint common,joint2},
    joint B4/.style={joint common,joint4},
    joint B8/.style={joint common,joint8},
    joint B16/.style={joint common,joint16},
    joint B32/.style={joint common,joint32}
}

\begin{groupplot}[
    main axis,
    group style={group name=rateplots1024, group size=2 by 1, horizontal sep=1.8cm}
]

\nextgroupplot[
    xlabel={SNR (dB)},
    ylabel={Rate (bits/channel use)},
    ymin=0,
    legend to name=legendtop1024,
    legend columns=3,
    legend cell align=left,
    legend style={font=\fontsize{7}{8}\selectfont, inner sep=1pt, row sep=1pt, column sep=8pt, cells={anchor=west}, draw=none}
]

\addplot[mutual information, forget plot] table[x=snr,y=mut_info,col sep=comma] {data/gaussian1024.csv};
\addplot[joint B1, forget plot] table[x=snr,y=rate_joint_B1,col sep=comma] {data/gaussian1024.csv};
\addplot[joint B2, forget plot] table[x=snr,y=rate_joint_B2,col sep=comma] {data/gaussian1024.csv};
\addplot[joint B4, forget plot] table[x=snr,y=rate_joint_B4,col sep=comma] {data/gaussian1024.csv};
\addplot[joint B8, forget plot] table[x=snr,y=rate_joint_B8,col sep=comma] {data/gaussian1024.csv};
\addplot[joint B16, forget plot] table[x=snr,y=rate_joint_B16,col sep=comma] {data/gaussian1024.csv};
\addplot[joint B32, forget plot] table[x=snr,y=rate_joint_B32,col sep=comma] {data/gaussian1024.csv};
\addplot[polar binary, forget plot] table[x=snr,y=rate_polar2,col sep=comma] {data/gaussian1024.csv};
\addplot[polar quaternary, forget plot] table[x=snr,y=rate_polar4,col sep=comma] {data/gaussian1024.csv};

\addlegendimage{mutual information}
\addlegendentry{$I(X;Y)$ / Ref.\ KS}
\addlegendimage{polar binary}
\addlegendentry{IS-P, $q=2$}
\addlegendimage{polar quaternary}
\addlegendentry{IS-P, $q=4$}

\nextgroupplot[
    xlabel={SNR (dB)},
    ylabel={KS statistic},
    ymode=log,
    legend to name=legendbottom1024,
    legend columns=6,
    legend cell align=left,
    legend style={font=\fontsize{7}{8}\selectfont, inner sep=1pt, row sep=1pt, column sep=8pt, cells={anchor=west}, draw=none}
]

\addplot[mutual information, forget plot] table[x=snr,y=ref_ks_joint_B1,col sep=comma] {data/gaussian1024.csv};
\addplot[joint B1, forget plot] table[x=snr,y=ks_joint_B1,col sep=comma] {data/gaussian1024.csv};
\addplot[joint B2, forget plot] table[x=snr,y=ks_joint_B2,col sep=comma] {data/gaussian1024.csv};
\addplot[joint B4, forget plot] table[x=snr,y=ks_joint_B4,col sep=comma] {data/gaussian1024.csv};
\addplot[joint B8, forget plot] table[x=snr,y=ks_joint_B8,col sep=comma] {data/gaussian1024.csv};
\addplot[joint B16, forget plot] table[x=snr,y=ks_joint_B16,col sep=comma] {data/gaussian1024.csv};
\addplot[joint B32, forget plot] table[x=snr,y=ks_joint_B32,col sep=comma] {data/gaussian1024.csv};
\addplot[polar binary, forget plot] table[x=snr,y=ks_polar2,col sep=comma] {data/gaussian1024.csv};
\addplot[polar quaternary, forget plot] table[x=snr,y=ks_polar4,col sep=comma] {data/gaussian1024.csv};

\addlegendimage{joint B1}
\addlegendentry{IS-C, $B=1$}
\addlegendimage{joint B2}
\addlegendentry{IS-C, $B=2$}
\addlegendimage{joint B4}
\addlegendentry{IS-C, $B=4$}
\addlegendimage{joint B8}
\addlegendentry{IS-C, $B=8$}
\addlegendimage{joint B16}
\addlegendentry{IS-C, $B=16$}
\addlegendimage{joint B32}
\addlegendentry{IS-C, $B=32$}

\end{groupplot}

\node[anchor=north, inner sep=0pt, yshift=-3pt] (legendtop1024) at (current bounding box.south) {\pgfplotslegendfromname{legendtop1024}};

\node[anchor=north, inner sep=0pt, yshift=-2pt] at (legendtop1024.south) {\pgfplotslegendfromname{legendbottom1024}};

\end{tikzpicture}
    \caption{Performance of polar-coded (IS-P) and chunked (IS-C) importance sampling with different orders $q$ and chunk sizes $B$, at $N=4096$ and $S=1024$. \emph{Left:} Rate vs.\ SNR. \emph{Right:} KS statistic of the simulated one-dimensional noise $\tilde{Z} = \tilde{Y} - X$ against $\mc{N}(0,\sigma^2)$ over 25 blocks. For scale, Ref.\ KS shows the statistic of an equal number of exact samples.}\label{fig:coding_rate_1024}
\end{figure*}

\begin{lemma}\label[lemma]{lem:is_results}
For a target distribution $P$ and iid proposals $U^S \sim Q^{\otimes S}$, define
\begin{IEEEeqnarray}{c}
    \hat{D}_S(U^S) = D_{\mathrm{KL}}(\operatorname{Cat}(\lambda_1, \ldots, \lambda_S) \Vert \operatorname{Unif}([S])) \label{eqn:kl_estimator_1}
\end{IEEEeqnarray}
where $\lambda_1, \ldots, \lambda_S$ are the normalized importance weights for $P$ and $Q$, using the uniform fallback convention of \eqref{eqn:index_distribution}.
Assume $P \ll Q$ and $D_{\mathrm{KL}}(P \Vert Q) < \infty$.
Then, $\lim_{S \to \infty} \E[\hat{D}_S(U^S)] = D_{\mathrm{KL}}(P \Vert Q)$.
Additionally, $\E[\hat{D}_S(U^S)] \leq D_{\mathrm{KL}}(P \Vert Q) + 1$ for every $S \geq 1$.
\end{lemma}

Proposition~1 and Theorem~1 of \cite{phan2026} give results for an estimator equivalent to that in \cref{lem:is_results} when $P$ and $Q$ have a common support.
Our estimator removes the need for a common support, which is useful because the supports of $P_Y$ and $P_{Y \mid X}$ often differ in channel simulation.
We prove \cref{lem:is_results} in \cref{sec:is_results_proof} via a modest generalization of the techniques in \cite{phan2026}, allowing us to prove our final result on the rate of polar-coded importance sampling.

\begin{theorem}\label{thm:asymptotic_rate_S}
Given $I(X;Y) < \infty$, $\lim_{S \to \infty} I(K; X, U^S) = I(X;Y)$.
\end{theorem}
\begin{IEEEproof}
We can write $I(K; X, U^S) = \log S - H(K \mid X, U^S) = \E[\hat{D}^S(U^S, X)]$
where $\hat{D}_S(U^S, x)$ is the self-normalized estimator defined in \cref{lem:is_results} with $P = P_{Y \mid X}(\cdot \mid x)$ and $Q = P_Y$.
For $P_X$-almost any $x$, $P_{Y \mid X}(\cdot \mid x) \ll P_Y$ and $D_{\mathrm{KL}}(P_{Y \mid X}(\cdot \mid x) \Vert P_Y) < \infty$, the latter being implied by $I(X;Y) < \infty$.

Using this and by the first part of \cref{lem:is_results}, $\lim_{S \to \infty} \allowbreak \E[\hat{D}_S(U^S, X) \mid X] = D_{\mathrm{KL}}(P_{Y \mid X}(\cdot \mid X) \Vert P_Y)$ almost surely.
The second part of \cref{lem:is_results} gives that $\E[\hat{D}_S(U^S, X) \mid X]$ is bounded above by $D_{\mathrm{KL}}(P_{Y \mid X}(\cdot \mid X) \Vert P_Y) + 1$.
This upper bound is integrable, as its expectation is $I(X;Y) + 1 < \infty$.
By dominated convergence, $\lim_{S \to \infty} \E[\hat{D}_S(U^S, X)] = \E[D_{\mathrm{KL}}(P_{Y \mid X}(\cdot \mid X) \Vert P_Y)] = I(X;Y)$.
\end{IEEEproof}

While \cref{thm:asymptotic_rate} establishes that the procedure to encode the index sequence is asymptotically efficient, \cref{thm:asymptotic_rate_S} establishes that its achievable rate can in turn approach the mutual information of the original channel as the number of samples increases.

\section{Experimental Results}\label{sec:experiments}
We demonstrate our approach for approximate AWGN channel simulation with $X \sim \mc{N}(0, 1)$ and $Y = X + Z$, where $Z \sim \mc{N}(0, \sigma^2)$.
We compare with the chunked one-shot importance sampling approach mentioned in \cref{sec:intro} and based on \cite{havasi2019}, using ordered random coding \cite{theis2022a,phan2024} to communicate the indices.
The chunk size is $B$.
For our scheme, we evaluate both the standard Ar{\i}kan matrix on $\mathbb{F}_2$ \cite{arikan2009}, and a $4 \times 4$ Reed-Solomon matrix on $\mathbb{F}_4$ \cite{mori2014}.

The blocklength is $N=4096$ and all schemes use a total of $2^{22}$ scalar proposals from $P_Y$, imposing an equal sampling budget.
This corresponds to $S=1024$ proposals per coordinate for polar-coded importance sampling, or per chunk for chunked importance sampling.
We estimate rates for each scheme from the negative log-probabilities of the transmitted symbols under the relevant coding distributions.
Arithmetic coding \cite{rissanen1976} can then achieve a rate at most $2/N$ bits/channel use above the estimate, when all symbols are grouped in one stream.
For polar-coded importance sampling, the coding distributions are the marginal disagreement probabilities $P_{\Delta_i}$, $i \in [N]$, which are estimated ahead of time for each level of the multilevel code using \num{5000} Monte Carlo iterations.
Chunked importance sampling models the indices by a Zipf rv truncated to $S$, with parameter $s = 1 + 1 / (B I(X;Y) + 1)$ \cite{li2024}.
We measure the coordinate-wise accuracy of the simulated noise by finding the residuals $\tilde{Z} = \tilde{Y} - X$ and their Kolmogorov-Smirnov (KS) statistic with respect to the target one-dimensional Gaussian CDF over 25 blocks, or around $10^5$ samples, averaged across 20 trials.

Results are shown in \cref{fig:coding_rate_1024}.
Chunked importance sampling (IS-C) is rate-efficient when the chunk size is large, but has substantial approximation error at medium-to-high SNRs with a constant proposal count.
Given the same number of proposals, the KS statistic of polar-coded importance sampling (IS-P) instead remains close to the exact-sampled reference up to 15--20$\, \mathrm{dB}$, while its coding rate closely tracks the mutual information.
Conversely, IS-C induces the same output distribution as IS-P when $B=1$, but suffers from larger per-symbol overhead as it does not exploit joint coding of indices across the block.
For IS-P, the 4-ary construction additionally improves on the binary multilevel code.

These results show that, by decoupling the coding blocklength from the sampling dimension, polar-coded importance sampling can reduce the communication overhead of approximate channel simulation while offering greater accuracy at a given sample count.

\FloatBarrier
\newpage
\section{AI Use Statement}
ChatGPT (GPT-6 and GPT-6.2) was used to discuss mathematical ideas and strategies, obtain critical feedback on the manuscript, and assist with writing code for the simulations and visualization.
In particular, ChatGPT suggested the use of a perturbation argument in \cref{sec:is_results_proof}.
The proofs and text were written by the authors.
The authors verified all adopted suggestions or code originating from generative AI tools and take full responsibility for the work.

\bibliography{bibliography}

\newpage
\onecolumn
\appendix
\subsection{Proof of Lemma~\ref{lem:one_level_rate}}\label[appendix]{sec:one_level_rate_proof}
If $\mathtt{enc}$, $\mathtt{dec}$ are an arithmetic encoder-decoder pair with access to the marginal probabilities $P_{\Delta_i}$ for each $i$, the expected message length satisfies \cite{rissanen1976}
\begin{IEEEeqnarray}{c}
    \frac{\E[\ell(M)]}{N} \leq \frac{1}{N} \sum_{i=1}^{N} H(\Delta_i) + \frac{2}{N}. \label{eqn:arithmetic_rate}
\end{IEEEeqnarray}
Fix $\delta \in (0, 1/2 \log q)$ and partition $[N]$ into the disjoint subsets
\begin{IEEEeqnarray}{rCl}
    \mc{B}_L & = & \{ i \in [N] : H(Z_i \mid Z^{i-1}, T^N) \in [0, \delta) \} \\
    \mc{B}_M & = & \{ i \in [N] : H(Z_i \mid Z^{i-1}, T^N) \in [\delta, \log q - \delta] \} \\
    \mc{B}_H & = & \{ i \in [N] : H(Z_i \mid Z^{i-1}, T^N) \in (\log q - \delta, \log q] \}.
\end{IEEEeqnarray}
We can then split up the rate bound using this partition as
\begin{IEEEeqnarray}{rCl}
    \frac{\E[\ell(M)]}{N} & \leq & \frac{1}{N} \sum_{i \in \mc{B}_L} H(\Delta_i) + \frac{1}{N} \sum_{i \in \mc{B}_M} H(\Delta_i) + \frac{1}{N} \sum_{i \in \mc{B}_H} H(\Delta_i) + \frac{2}{N} \\
    & \leq &  \frac{(\abs{\mc{B}_L} + \abs{\mc{B}_M}) \log q}{N} + \frac{1}{N} \sum_{i \in \mc{B}_H} H(\Delta_i) + \frac{2}{N}.
\end{IEEEeqnarray}
To obtain a lower bound on the probability that $\Delta_i = 0$, we use a fact concerning the exponential race coupling used between the encoder and decoder in \cref{alg:polar_sim}.
In particular, the probability of agreement under such a coupling between distributions $P$ and $Q$ on a common finite alphabet is at least $(1 - D_{\mathrm{TV}}(P, Q)) / (1 + D_{\mathrm{TV}}(P, Q))$ \cite{daliri2025}.
Define $D_i = D_{\mathrm{TV}}(P_{Z_i \mid Z^{i-1}, T^N}(\cdot \mid Z^{i-1}, T^N), \operatorname{Unif}(\mathbb{F}_q))$.
Then,
\begin{IEEEeqnarray}{c}
    \Pr[\Delta_i \neq 0 \mid Z^{i-1}, T^N] \leq 1 - \frac{1 - D_i}{1 + D_i} = \frac{2 D_i}{1 + D_i} \leq 2 D_i.
\end{IEEEeqnarray}
By Pinsker's inequality,
\begin{IEEEeqnarray}{rCl}
    \Pr[\Delta_i \neq 0 \mid Z^{i-1}, T^N] & \leq & (2 \ln 2 D_{\mathrm{KL}}(P_{Z_i \mid Z^{i-1}, T^N}(\cdot \mid Z^{i-1}, T^N) \Vert \operatorname{Unif}(\mathbb{F}_q)))^{1/2} \\
    & = & (2 \ln 2 (\log q - h_{Z_i \mid Z^{i-1}, T^N}(Z^{i-1}, T^N)))^{1/2} \label{eqn:pinsker_step}
\end{IEEEeqnarray}
where we have defined $h_{Z_i \mid Z^{i-1}, T^N}(z^{i-1}, t^N) = H(Z_i \mid Z^{i-1} = z^{i-1}, T^N = t^N)$.
Let $r_i = \Pr[\Delta_i \neq 0]$.
Taking the expectation of \eqref{eqn:pinsker_step} and using Jensen's inequality then gives
\begin{IEEEeqnarray}{c}
    r_i = \E[\Pr[\Delta_i \neq 0 \mid Z^{i-1}, T^N]] \leq (2 \ln 2(\log q - H(Z_i \mid Z^{i-1}, T^N)))^{1/2}.
\end{IEEEeqnarray}
Introducing $R_i = \1\{ \Delta_i \neq 0 \}$, we have the elementary inequality $H(\Delta_i) = H(\Delta_i, R_i) = H(R_i) + H(\Delta_i \mid R_i) \leq h_2(r_i) + r_i \log(q-1)$, where $h_2$ is the binary entropy function.
Since $h_2(r_i)$ is increasing for $r_i \in [0, 1/2]$ and attains its maximum when $r_i = 1/2$, we can write
\begin{IEEEeqnarray}{rCl}
    H(\Delta_i) & \leq & h_2\biggl( \min\biggl\{ (2 \ln 2(\log q - H(Z_i \mid Z^{i-1}, T^N)))^{1/2}, \frac{1}{2} \biggr\} \biggr) \nonumber \\
    && \< + (2 \ln 2(\log q - H(Z_i \mid Z^{i-1}, T^N)))^{1/2} \log(q - 1).
\end{IEEEeqnarray}
Assume $\delta \leq 1 / (8 \ln 2)$ so that $\sqrt{2 \delta \ln 2} \leq 1/2$.
For any $i \in \mc{B}_H$, $\log q - H(Z_i \mid Z^{i-1}, T^N) \leq \delta$, which gives $H(\Delta_i) \leq h_2(\sqrt{2 \delta \ln 2}) + \log(q - 1) \sqrt{2 \delta \ln 2}$.
Summing over all $i \in \mc{B}_H$ and since $\abs{\mc{B}_H} \leq N$,
\begin{IEEEeqnarray}{c}
    \frac{1}{N} \sum_{i \in \mc{B}_H} H(\Delta_i) \leq h_2(\sqrt{2 \delta \ln 2}) + \log(q - 1) \sqrt{2 \delta \ln 2}.
\end{IEEEeqnarray}
Using the polarization property in \eqref{eqn:polarization}, for our choice of $\delta$ there exists some $N_0$ such that for all $N \geq N_0$, $\abs{\mc{B}_M} / N \leq \delta$.
Thus for all sufficiently large $N$,
\begin{IEEEeqnarray}{rCl}
    \IEEEeqnarraymulticol{3}{l}{
        (\log q - \delta) \abs{\mc{B}_H} \leq \sum_{i=1}^{N} H(Z_i \mid Z^{i-1}, T^N) \leq \delta \abs{B_L} + (\log q - \delta) \abs{\mc{B}_M} + \log q \abs{\mc{B}_H}
    }\\* \
    & \implies & (\log q - \delta) \abs{\mc{B}_H} \leq N H(V \mid T) \leq \delta \abs{\mc{B}_L} + (\log q - \delta) \abs{\mc{B}_M} + \log q \abs{\mc{B}_H} \\
    & \implies & \frac{(\log q - \delta) \abs{\mc{B}_H}}{N} \leq H(V \mid T) \leq \delta (1 + \log q) + \frac{\log q \abs{\mc{B}_H}}{N} \\
    & \implies & \frac{\abs{\mc{B}_H}}{N} \geq \frac{H(V \mid T)}{\log q} - \delta \biggl( 1 + \frac{1}{\log q} \biggr)
\end{IEEEeqnarray}
where we have used the fact that the polar transform $V^N = Z^N G^{\otimes n}$ is a bijection and hence entropy-preserving to simplify $\sum_{i=1}^{N} H(Z_i \mid Z^{i-1}, T^N) = H(Z^N \mid T^N) = H(V^N \mid T^N) = N H(V \mid T)$.
As $\mc{B}_L$ and $\mc{B}_H$ are disjoint,
\begin{IEEEeqnarray}{c}
    \frac{\abs{\mc{B}_L}}{N} \leq 1 - \frac{\abs{\mc{B}_H}}{N} \leq 1 - \frac{H(V \mid T)}{\log q} + \delta \biggl( 1 + \frac{1}{\log q} \biggr).
\end{IEEEeqnarray}
Going back to \eqref{eqn:arithmetic_rate},
\begin{IEEEeqnarray}{c}
    \frac{\E[\ell(M)]}{N} \leq \log q - H(V \mid T) + \frac{2}{N} + g(\delta)
\end{IEEEeqnarray}
where $g(\delta) = \delta(1 + 2 \log q) + h_2(\sqrt{2 \delta \ln 2}) + \log(q - 1) \sqrt{2 \delta \ln 2}$ satisfies $\lim_{\delta \to 0} g(\delta) = 0$.
Taking the limit as $N \to \infty$ and noting that $\delta$ can be made arbitrarily small completes the proof. \hfill \IEEEQED{}

\subsection{Proof of Theorem~\ref{thm:output_dist_single}}\label[appendix]{sec:output_dist_single_proof}
We want to bound the expected TV distance.
Let $\mu$ be the reference measure on $\mc{X}$ and $\nu$ the reference measure on $\mc{Y}$.
First note that
\begin{IEEEeqnarray}{rCl}
    \bar{D} & = & \frac{1}{2} \int p_X(x) \int \abs{p_{Y \mid X}(y \mid x) - p_{\tilde{Y} \mid X}(y \mid x)} \, \nu(dy) \, \mu(dx) \\
    & = & \frac{1}{2} \int \abs{p_{X,Y}(x,y) - p_{X,\tilde{Y}}(x,y)} \, (\mu \times \nu)(dx, dy) \\
    & = & D_{\mathrm{TV}}(P_{X,Y}, P_{X, \tilde{Y}})
\end{IEEEeqnarray}
by Fubini's theorem as $\abs{p_{X,Y}(x,y) - p_{X,\tilde{Y}}(x,y)}$ is integrable, and where $P_{X,Y} = P_X P_{Y \mid X}$ and $P_{X,\tilde{Y}} = P_X P_{\tilde{Y} \mid X}$.
Therefore we proceed by bounding the TV distance between $P_{X,Y}$ and $P_{X,\tilde{Y}}$.
If $\varepsilon \geq 1/4$ then the claim is trivial.
Assume then that $\varepsilon \in (0, 1/4)$.

We begin by adapting the truncation argument from \cite{chatterjee2018} to the joint distribution by conditioning on $X$ where necessary and incorporating the uniform fallback convention whenever the importance weights vanish.
For a measurable function $f \in L^2(P_{X,Y})$ define
\begin{IEEEeqnarray}{c}
    I(f) = \E[f(X,Y) \mid X], \ I_S(f) = \frac{1}{S} \sum_{i=1}^{S} f(X, U_i) w(U_i \mid X) \text{ and } \norm{f}_{P_{X,Y}} = \sqrt{\E[f(X,Y)^2]}
\end{IEEEeqnarray}
where the importance weights are $w(u \mid x) = p_{Y \mid X}(u \mid x) / p_Y(u)$ as introduced in \cref{sec:is_intro}.
Note that
\begin{IEEEeqnarray}{c}
    \E[I_S(f) \mid X] = \E[f(X, U) w(U \mid X) \mid X] = \E[f(X, Y) \mid X] = I(f)
\end{IEEEeqnarray}
where $U \sim P_Y$.
Let $a = 2^{I(X;Y) + t/2}$ and define $h(x,y) = f(x,y)$ if $w(y \mid x) \leq a$ and $0$ otherwise.
Using the triangle inequality,
\begin{IEEEeqnarray}{c}
    \abs{I_S(f) - I(f)} \leq \abs{I_S(f) - I_S(h)} + \abs{I_S(h) - I(h)} + \abs{I(h) - I(f)}.
\end{IEEEeqnarray}
First,
\begin{IEEEeqnarray}{rCl}
    \E[\abs{I(h) - I(f)}] & \leq & \E[\abs{h(X,Y) - f(X,Y)}] \\
    & = & \E[\abs{f(X,Y)} \1\{ w(Y \mid X) > a \}] \\
    & \leq & \norm{f}_{P_{X,Y}} \sqrt{\Pr[w(Y \mid X) > a]} \label{eqn:bound_1}
\end{IEEEeqnarray}
and, following \cite{chatterjee2018},
\begin{IEEEeqnarray}{rCl}
    \E[\abs{I_S(f) - I_S(h)}] & \leq & \E[\abs{f(X, U) w(U \mid X) - h(X, U) w(U \mid X)}] \\
    & = & \E[\abs{f(X, Y) \1\{ w(Y \mid X) > a \}}] \\
    & \leq & \norm{f}_{P_{X,Y}} \sqrt{\Pr[w(Y \mid X) > a]}. \label{eqn:bound_2}
\end{IEEEeqnarray}
Third, the pairs $\{ (X, U_i) \}_{i=1}^{S}$ are conditionally independent given $X$, so
\begin{IEEEeqnarray}{rCl}
    \E[\abs{I_S(h) - I(h)}] & = & \E[\E[\abs{I_S(h) - I(h)} \mid X]] \\
    & \leq & \E[\sqrt{\Var(I_S(h) \mid X)}] \\
    & = & \E\biggl[ \sqrt{\frac{\Var(h(X, U) w(U \mid X) \mid X)}{S}} \biggr] \\
    & \leq & \E\biggl[ \sqrt{\frac{\E[h(X, U)^2 w(U \mid X)^2 \mid X]}{S}} \biggr] \\
    & \leq & \E\biggl[ \sqrt{\frac{a \E[f(X, U)^2 w(U \mid X) \mid X]}{S}} \biggr] \\
    & \leq & \sqrt{\frac{a}{S}} \sqrt{\E[f(X, U)^2 w(U \mid X)]} \\
    & = & \sqrt{\frac{a}{S}} \sqrt{\E[f(X, Y)^2]} \\
    & = & \norm{f}_{P_{X,Y}} \sqrt{\frac{a}{S}}. \label{eqn:bound_3}
\end{IEEEeqnarray}
Combining the bounds in \eqref{eqn:bound_1}, \eqref{eqn:bound_2} and \eqref{eqn:bound_3},
\begin{IEEEeqnarray}{c}
    \E[\abs{I_S(f) - I(f)}] \leq \norm{f}_{P_{X,Y}} \bigl( 2^{-t/4} + 2 \sqrt{\Pr[w(Y \mid X) > a]} \bigr).
\end{IEEEeqnarray}
Introduce the self-normalized estimator
\begin{IEEEeqnarray}{c}
    J_S(f) = \begin{cases}
        \frac{\sum_{i=1}^{S} f(X, U_i) w(U_i \mid X)}{\sum_{i=1}^{S} w(U_i \mid X)}, & \sum_{i=1}^{S} w(U_i \mid X) > 0 \\
        \frac{1}{S} \sum_{i=1}^{S} f(X, U_i), & \sum_{i=1}^{S} w(U_i \mid X) = 0,
    \end{cases}
\end{IEEEeqnarray}
which agrees with the fallback convention used in \cref{eqn:index_distribution}.
Define
\begin{IEEEeqnarray}{c}
    b = \sqrt{\frac{a}{S}} + 2 \sqrt{\Pr[w(Y \mid X) > a]}.
\end{IEEEeqnarray}
Let $\delta > 0$.
As in \cite{chatterjee2018}, Markov's inequality gives
\begin{IEEEeqnarray}{c}
    \Pr[\abs{I_S(1) - 1} \geq \varepsilon] \leq \frac{b}{\varepsilon} \text{ and }
    \Pr[\abs{I_S(f) - I(f)} \geq \delta] \leq \frac{\norm{f}_{P_{X,Y}} b}{\delta}.
\end{IEEEeqnarray}
On the event that $\abs{I_S(1) - 1} < \varepsilon$ and $\abs{I_S(f) - I(f)} < \delta$, the normalizer is strictly positive and the inequality
\begin{IEEEeqnarray}{rCl}
    \abs{J_S(f) - I(f)} < \frac{\delta + \abs{I(f)} \varepsilon}{1 - \varepsilon}
\end{IEEEeqnarray}
from \cite{chatterjee2018} holds.
Using a similar approach to \cite{theis2022a}, define $A = \{ (x,y) \in \mc{X} \times \mc{Y} : p_{X,Y}(x,y) \geq p_{X,\tilde{Y}}(x,y) \}$ and let $f : \mc{X} \times \mc{Y} \to \mathbb{R}$ be defined by
\begin{IEEEeqnarray}{c}
    f(x,y) = \begin{cases}
        1, & (x,y) \in A \\
        -1, & (x,y) \in A^c.
    \end{cases}
\end{IEEEeqnarray}
Then $\abs{I(f)} \leq 1$ and $\norm{f}_{P_{X,Y}} = 1$.
Take $\varepsilon = \sqrt{b}$ and $\delta = \varepsilon$ to see that
\begin{IEEEeqnarray}{c}
    \Pr\biggl[ \abs{J_S(f) - I(f)} \geq \frac{2 \varepsilon}{1 - \varepsilon} \biggr] \leq 2 \varepsilon \text{ where } \varepsilon = \bigl( 2^{-t/4} + 2 \sqrt{\Pr[w(Y \mid X) > a]} \bigr)^{1/2}.
\end{IEEEeqnarray}
Let the \enquote{bad} event be
\begin{IEEEeqnarray}{c}
    E = \biggl\{ \abs{J_S(f) - I(f)} \geq \frac{2 \varepsilon}{1 - \varepsilon} \biggr\}.
\end{IEEEeqnarray}
Then,
\begin{IEEEeqnarray}{rCl}
    2 D_{\mathrm{TV}}(P_{X,Y}, P_{X,\tilde{Y}}) & = & \int \abs{p_{X,Y}(x,y) - p_{X,\tilde{Y}}(x,y)} \, (\mu \times \nu)(dx, dy) \\
    & = & \int_A p_{X,Y}(x,y) - p_{X,\tilde{Y}}(x,y) \, (\mu \times \nu)(dx, dy) + \int_{A^c} p_{X,\tilde{Y}}(x,y) - p_{X,Y}(x,y) \, (\mu \times \nu)(dx, dy) \IEEEeqnarraynumspace \\
    & = & P_{X,Y}(A) - P_{X,\tilde{Y}}(A) + P_{X,\tilde{Y}}(A^c) - P_{X,Y}(A^c) \\
    & = & \abs{\E_{P_{X,Y}}[f(X,Y)] - \E_{P_{X,\tilde{Y}}}[f(X,\tilde{Y})]} \\
    & = & \abs{\E[I(f)] - \E[J_S(f)]} \\
    & \leq & \E[\abs{J_S(f) - I(f)}] \\
    & \leq & 2 \Pr[E] + (1 - \Pr[E]) \frac{2 \varepsilon}{1 - \varepsilon} \\
    & \leq & 8 \varepsilon,
\end{IEEEeqnarray}
establishing the required bound. \hfill \IEEEQED{}

\subsection{Proof of Corollary~\ref{corr:output_dist_single_bounded}}\label[appendix]{sec:output_dist_single_bounded_proof}
As assumed throughout this work, $\E[\iota_{X;Y}(X;Y)] = I(X;Y)$ is finite.
Considering the negative part of the information density and its expectation,
\begin{IEEEeqnarray}{rCl}
    \E[(\iota_{X;Y}(X;Y))^-] & = & \E_{P_{X,Y}}\biggl[ \biggl( \log \frac{p_{X,Y}(X,Y)}{p_X(X) p_Y(Y)} \biggr)^- \biggr] \\
    & = & \E_{P_X \times P_Y}\biggl[ \biggl( \frac{p_{X,Y}(X,Y)}{p_X(X) p_Y(Y)} \log \frac{p_{X,Y}(X,Y)}{p_X(X) p_Y(Y)} \biggr)^- \biggr].
\end{IEEEeqnarray}
Adopting the continuous extension of $f(x) = x \log x$ to $[0, \infty)$, with $0 \log 0 = 0$, $(x \log x)^-$ is uniformly bounded by $c = (e \ln 2)^{-1}$.
Therefore, $\E[(\iota_{X;Y}(X;Y))^-] \leq c$.
Hence the expectation of the positive part of the information density is finite and can be written as
\begin{IEEEeqnarray}{rCl}
    \E[(\iota_{X;Y}(X;Y))^+] & = & \E[\iota_{X;Y}(X;Y)] + \E[(\iota_{X;Y}(X;Y))^-] \\
    & \leq & I(X;Y) + c.
\end{IEEEeqnarray}
Concluding by following the steps used to prove Corollary~3.2 in \cite{theis2022a},
\begin{IEEEeqnarray}{rCl}
    \Pr[\iota_{X;Y}(X;Y) > I(X;Y) + t/2] & = & \Pr[(\iota_{X;Y}(X;Y))^+ > I(X;Y) + t/2] \\
    & \leq & \Pr[(\iota_{X;Y}(X;Y))^+ - \E[(\iota_{X;Y}(X;Y))^+] > t/2 - c] \\
    & \leq & \exp\biggl( -\frac{2 (t/2 - c)^2}{\Omega^2} \biggr) \label{eqn:hoeffding_step}
\end{IEEEeqnarray}
and
\begin{IEEEeqnarray}{rCl}
    \varepsilon & \leq & \biggl( 2^{-t/4} + 2 \exp\biggl( -\frac{(t/2 - c)^2}{\Omega^2} \biggr) \biggr)^{1/2} \\
    & \leq & 2^{-t/8} + \sqrt{2} \exp\biggl( -\frac{(t/2 - c)^2}{2\Omega^2}  \biggr) \label{eqn:sqrt_step}
\end{IEEEeqnarray}
where \eqref{eqn:hoeffding_step} is by Hoeffding's inequality. 
Combining with \cref{thm:output_dist_single} shows the bound. \hfill \IEEEQED{}

\subsection{Proof of Theorem~\ref{thm:output_dist_converse}}\label[appendix]{sec:output_dist_converse_proof}
Set $a = 2^{N (I(X;Y) - \delta / 2)}$.
Let the function $f(x^N, y^N)$ be defined by
\begin{IEEEeqnarray}{c}
    f(x^N, y^N) = \1\{ w(y^N \mid x^N) \leq a \}.
\end{IEEEeqnarray}
The estimator $I(f) = \E[f(X^N, Y^N) \mid X^N]$ has $\E[I(f)] = \Pr[w(Y^N \mid X^N) \leq a]$.
Markov's inequality gives
\begin{IEEEeqnarray}{c}
    \Pr[w(U^N \mid X^N) \geq a] \leq \frac{\E[w(U^N \mid X^N)]}{a} = \frac{1}{a}
\end{IEEEeqnarray}
where $U^N \sim P_Y^{\otimes N}$.
Now recall
\begin{IEEEeqnarray}{c}
    J_{S_N}(f) = \begin{cases}
        \frac{\sum_{i=1}^{S_N} f(X^N, U_i^N) w(U_i^N \mid X^N)}{\sum_{i=1}^{S_N} w(U_i^N \mid X^N)}, & \sum_{i=1}^{S_N} w(U_i^N \mid X^N) > 0 \\
        \frac{1}{S_N} \sum_{i=1}^{S_N} f(X^N, U_i^N), & \sum_{i=1}^{S_N} w(U_i^N \mid X^N) = 0.
    \end{cases} 
\end{IEEEeqnarray}
The event $\{ J_{S_N}(f) \neq 1 \}$ satisfies
\begin{IEEEeqnarray}{c}
    \{ J_{S_N}(f) \neq 1 \} \subseteq \bigcup_{i=1}^{S_N} \{ w(U_i^N \mid X^N) > a \}.
\end{IEEEeqnarray}
By the union bound,
\begin{IEEEeqnarray}{c}
    \Pr[J_{S_N}(f) \neq 1] \leq \sum_{i=1}^{S_N} \Pr[w(U_i^N \mid X^N) > a] \leq \frac{S_N}{a}
\end{IEEEeqnarray}
and so $\Pr[J_{S_N}(f) = 1] \geq 1 - S_N / a$, from which $\E[J_{S_N}(f)] \geq \Pr[J_{S_N}(f) = 1] \geq 1 - S_N / a$ as $J_{S_N}(f)$ is nonnegative.
Let $g(x^N, y^N) = 2 f(x^N, y^N) - 1$ and note that $\norm{g}_\infty \leq 1$.
Then,
\begin{IEEEeqnarray}{rCl}
    \bar{D}_N & \geq & \frac{1}{2} \abs{\E[J_{S_N}(g)] - \E[I(g)]} \\
    & = & \abs{\E[J_{S_N}(f)] - \E[I(f)]} \\
    & \geq & 1 - \frac{S_N}{a} - \Pr[w(Y^N \mid X^N) \leq a] \\
    & = & 1 - S_N 2^{-N(I(X;Y) - \delta / 2)} - \Pr[\iota_{X^N;Y^N}(X^N;Y^N) \leq N(I(X;Y) - \delta / 2)].
\end{IEEEeqnarray}
By the strong law of large numbers, 
\begin{IEEEeqnarray}{c}
    \lim_{N \to \infty} \frac{1}{N} \iota_{X^N;Y^N}(X^N;Y^N) = \lim_{N \to \infty} \frac{1}{N} \sum_{i=1}^{N} \iota_{X;Y}(X_i;Y_i) = \E[\iota_{X;Y}(X;Y)] = I(X;Y)
\end{IEEEeqnarray}
almost surely, so for all $\delta > 0$,
\begin{IEEEeqnarray}{c}
    \lim_{N \to \infty} \Pr[\iota_{X^N;Y^N}(X^N;Y^N) \leq N(I(X;Y) - \delta / 2)] = 0.
\end{IEEEeqnarray}
If $S_N \leq 2^{N(I(X;Y) - \delta)}$ for all sufficiently large $N$, $S_N 2^{-N(I(X;Y) - \delta / 2)} \leq 2^{-N \delta / 2}$ for such $N$.
As $\bar{D}_N \leq 1$, this completes the proof. \hfill \IEEEQED{}

\subsection{Proof of Lemma~\ref{lem:is_results}}\label[appendix]{sec:is_results_proof}
Throughout, we again adopt the convention $0 \log 0 = 0$, as is usual when dealing with KL divergences, in order to use the continuous extension of $f(x) = x \log x$ to $[0, \infty)$.
Let $W_j = p(U_j) / q(U_j)$.
Using the definition of the density ratio and absolute continuity, since $U_j \sim Q$, $\E[W_j] = 1$ and $\E[W_j \log W_j] = D_{\mathrm{KL}}(P \Vert Q)$ for each $j \in [S]$.
Let $\bar{W}_S = \sum_{j=1}^{S} W_j / S$.
Summarizing and applying the strong law of large numbers, for the sequence $W_1, W_2, \ldots$,
\begin{IEEEeqnarray}{c}
    0 \leq W_j < \infty \text{ a.s.}, \ \lim_{S \to \infty} \bar{W}_S = 1 \text{ a.s.}, \ \lim_{S \to \infty} \frac{1}{S} \sum_{j=1}^{S} W_j \log W_j = D_{\mathrm{KL}}(P \Vert Q) \text{ a.s.} \label{eqn:wj_props}
\end{IEEEeqnarray}
where by assumption $D_{\mathrm{KL}}(P \Vert Q) < \infty$.
Define
\begin{IEEEeqnarray}{c}
    A_S = \begin{cases}
        W_1 / \bar{W}_S, & \bar{W}_S > 0 \\
        1, & \bar{W}_S = 0.
    \end{cases}
\end{IEEEeqnarray}
By exchangeability, $\E[\hat{D}_S(U^S)] = \E[A_S \log A_S]$.
This naturally incorporates the convention of using a uniform fallback for the estimator when $\bar{W}_S = 0$, as in this case the divergence from the uniform distribution is zero.
Moreover, $\lim_{S \to \infty} \bar{W}_S = 1$ almost surely implies $\lim_{S \to \infty} A_S = W_1$ almost surely.

To prove the first part, we continue by splitting $A_S \log A_S$ into positive and negative components as done in \cite{phan2026}, namely $(A_S \log A_S)^+$ and $(A_S \log A_S)^-$.
Note the bounds
\begin{IEEEeqnarray}{c}
    0 \leq (A_S \log A_S)^+ \leq S \log S \text{ and } 0 \leq (A_S \log A_S)^- \leq (e \ln 2)^{-1}. \label{eqn:A_S_bounds}
\end{IEEEeqnarray}
Thus, for each $S$, $\E[(A_S \log A_S)^+]$ and $\E[(A_S \log A_S)^-]$ are finite.
As a result,
\begin{IEEEeqnarray}{c}
    \E[\hat{D}_S(U^S)] = \E[(A_S \log A_S)^+] - \E[(A_S \log A_S)^-] \label{eqn:A_S_split}
\end{IEEEeqnarray}
where both expectations on the right hand side are finite.
Recall that $\E[W_1 \log W_1] = D_{\mathrm{KL}}(P \Vert Q) < \infty$ by assumption.
Since $W_1 \geq 0$, $0 \leq (W_1 \log W_1)^- \leq (e \ln 2)^{-1}$ and $\E[(W_1 \log W_1)^-]$ is finite.
Then,
\begin{IEEEeqnarray}{c}
    D_{\mathrm{KL}}(P \Vert Q) = \E[(W_1 \log W_1)^+] - \E[(W_1 \log W_1)^-] \label{eqn:W_1_split}
\end{IEEEeqnarray}
and both expectations on the right hand side are finite.
Having established the bounds in \eqref{eqn:A_S_bounds} and the almost sure convergence of $A_S$ to $W_1$, following the remaining steps in Appendix~A of \cite{phan2026} shows $\lim_{S \to \infty} \E[(A_S \log A_S)^+] = \E[(W_1 \log W_1)^+]$ and $\lim_{S \to \infty} \E[(A_S \log A_S)^-] = \E[(W_1 \log W_1)^-]$.
Combining \eqref{eqn:A_S_split} and \eqref{eqn:W_1_split} then gives the desired convergence in expectation for $\hat{D}_S(U^S)$.

For the second part, we take a somewhat different approach and directly extend the result of Theorem~1 in \cite{phan2026}, where it is stated assuming a common support, via a perturbation argument.
To do so we consider in addition to $\hat{D}_S(U^S)$ the perturbed estimator on the same set of proposals $U^S$,
\begin{IEEEeqnarray}{c}
    \hat{D}_S^{(\varepsilon)}(U^S) = D_{\mathrm{KL}}(\operatorname{Cat}(\lambda_1^{(\varepsilon)}, \ldots, \lambda_S^{(\varepsilon)}) \Vert \operatorname{Unif}([S])) \text{ where } \lambda_k^{(\varepsilon)} = \frac{W_k^{(\varepsilon)}}{\sum_{j=1}^{S} W_j^{(\varepsilon)}},
\end{IEEEeqnarray}
$0 < \varepsilon < 1$.
The importance weights are now defined with respect to the perturbed target distribution $(1 - \varepsilon) P + \varepsilon Q$, i.e.
\begin{IEEEeqnarray}{c}
    W_j^{(\varepsilon)} = \frac{(1 - \varepsilon) p(U_j) + \varepsilon q(U_j)}{q(U_j)}.
\end{IEEEeqnarray}
Still with $P \ll Q$, the distributions $Q$ and $(1 - \varepsilon) P + \varepsilon Q$ now have the same support, and $W_j^{(\varepsilon)} > 0$ almost surely.
No fallback is needed in the definition of $\hat{D}_S^{(\varepsilon)}(U^S)$, and the perturbed estimator satisfies the requirements to apply Theorem~1 from \cite{phan2026} directly.
We get
\begin{IEEEeqnarray}{rCl}
    \E[\hat{D}_S^{(\varepsilon)}(U^S)] & \leq & D_{\mathrm{KL}}(((1 - \varepsilon) P + \varepsilon Q) \Vert Q) + 1 \label{eqn:thm1_step}\\
    & \leq & (1 - \varepsilon) D_{\mathrm{KL}}(P \Vert Q) + 1 \label{eqn:convexity_step} \\
    & \leq & D_{\mathrm{KL}}(P \Vert Q) + 1
\end{IEEEeqnarray}
where \eqref{eqn:thm1_step} applies Theorem~1 from \cite{phan2026}, and \eqref{eqn:convexity_step} uses the convexity of the KL divergence.

Next rewrite
\begin{IEEEeqnarray}{c}
    \lambda_j^{(\varepsilon)} = \frac{(1 - \varepsilon) W_j + \varepsilon}{(1 - \varepsilon) S \bar{W}_S + S \varepsilon}
\end{IEEEeqnarray}
where $W_j$ is almost surely finite for each $j \in [S]$. 
It is easy to see that $(\lambda_1^{(\varepsilon)}, \ldots, \lambda_S^{(\varepsilon)})$ defines a probability distribution on $[S]$ for $0 < \varepsilon < 1$, because $0 \leq \lambda_j^{(\varepsilon)} \leq 1$ and $\sum_{j=1}^{S} \lambda_j^{(\varepsilon)} = 1$. 
Holding $S$ fixed, there are two cases.
First, if $\bar{W}_S = 0$, $W_j = 0$ follows as the weights are all nonnegative, and $\lambda_j^{(\varepsilon)} = 1/S = \lambda_j$.
Second, if $\bar{W}_S > 0$, the limit can be evaluated directly to get $\lim_{\varepsilon \to 0} \lambda_j^{(\varepsilon)} = W_j / (S \bar{W}_S)$.
Combining the two cases, $\lim_{\varepsilon \to 0} \lambda_j^{(\varepsilon)} = \lambda_j$ almost surely.

Next, as $f(x_1, \ldots, x_S) = \sum_{j=1}^{S} x_j \log(S x_j)$ is continuous on $[0, \infty)^S$ under the convention $0 \log 0 = 0$, we get
\begin{IEEEeqnarray}{c}
    \lim_{\varepsilon \to 0} \hat{D}_S^{(\varepsilon)}(U^S) = \lim_{\varepsilon \to 0} f(\lambda_1^{(\varepsilon)}, \ldots, \lambda_S^{(\varepsilon)}) = f(\lambda_1, \ldots, \lambda_S) = \hat{D}_S(U^S) \text{ a.s.}
\end{IEEEeqnarray}
Finally, since $\hat{D}_S^{(\varepsilon)}(U^S)$ is a KL divergence from the uniform distribution on $[S]$, it is uniformly bounded between $0$ and $\log S$.
Dominated convergence then gives $\lim_{\varepsilon \to 0} \E[\hat{D}_S^{(\varepsilon)}(U^S)] = \E[\hat{D}_S(U^S)]$.
We conclude that 
\begin{IEEEeqnarray}{c}
    \E[\hat{D}_S(U^S)] \leq D_{\mathrm{KL}}(P \Vert Q) + 1
\end{IEEEeqnarray}
which establishes the second part of the lemma. \hfill \IEEEQED{}

\subsection{Additional Experimental Results}\label[appendix]{sec:experiments_extra}
\begin{figure*}[t]
    \centering
    \begin{tikzpicture}
\definecolor{polar2}{HTML}{111111}
\definecolor{polar4}{HTML}{D62728}
\definecolor{jointblue}{HTML}{356987}

\pgfplotsset{
    main axis/.style={
        scale only axis,
        width=4.5cm,
        height=3.8cm,
        axis lines=left,
        axis line style={-},
        enlarge x limits=false,
        xmin=0.002, xmax=0.5,
        tick label style={font=\fontsize{7}{8}\selectfont},
        label style={font=\fontsize{8}{9}\selectfont},
        tick align=inside,
        major tick length=2pt,
        minor tick length=1pt,
        grid=major,
        grid style={gray!18},
    },
    polar binary/.style={
        solid,
        line width=1pt,
        mark=square*,
        mark size=1.6pt,
        polar2,
    },
    polar quaternary/.style={
        solid,
        line width=1pt,
        mark=square*,
        mark size=1.6pt,
        polar4,
    },
    joint/.style={
        dashed,
        line width=0.85pt,
        mark=*,
        mark size=1.1pt,
        mark options={solid},
        jointblue,
        nodes near coords,
        point meta=explicit symbolic,
        every node near coord/.append style={
            font=\scriptsize,
            anchor=south west,
            inner sep=2pt,
        },
    },
    mutual information/.style={
        gray,
        densely dotted,
        line width=1pt,
        mark=none,
    },
}

\begin{groupplot}[
    main axis,
    group style={group name=tradeoffplots1024, group size=3 by 1, horizontal sep=0.6cm}
]

\nextgroupplot[
    xlabel={KS statistic},
    ylabel={Rate (bits/channel use)},
    xmode=log,
    legend to name=tradeofflegend1024,
    legend columns=-1,
    legend cell align=left,
    legend style={font=\fontsize{7}{8}\selectfont, inner sep=1pt, row sep=1pt, column sep=8pt, cells={anchor=west}, draw=none},
    title={$\mathrm{SNR}=\SI{-5}{\deci\bel}$}
]
\addplot[mutual information, domain=0.002:0.5, samples=2, forget plot] {0.5*ln(1+10^(-5/10))/ln(2)};
\addplot[joint, forget plot] table[col sep=comma, x=ks, y=rate, meta=chunk_size] {data/tradeoff1024/snr_-5_joint.csv};
\addplot[polar binary, only marks, forget plot] table[col sep=comma, x=ks, y=rate] {data/tradeoff1024/snr_-5_polar2.csv};
\addplot[polar quaternary, only marks, forget plot] table[col sep=comma, x=ks, y=rate] {data/tradeoff1024/snr_-5_polar4.csv};

\addlegendimage{mutual information}
\addlegendentry{$I(X;Y)$}
\addlegendimage{polar binary}
\addlegendentry{IS-P, $q=2$}
\addlegendimage{polar quaternary}
\addlegendentry{IS-P, $q=4$}
\addlegendimage{joint}
\addlegendentry{IS-C, $B$ indicated}

\nextgroupplot[
    xlabel={KS statistic},
    xmode=log,
    title={$\mathrm{SNR}=\SI{5}{\deci\bel}$}
]
\addplot[mutual information, domain=0.002:0.5, samples=2] {0.5*ln(1+10^(5/10))/ln(2)};
\addplot[joint] table[col sep=comma, x=ks, y=rate, meta=chunk_size] {data/tradeoff1024/snr_5_joint.csv};
\addplot[polar binary, only marks] table[col sep=comma, x=ks, y=rate] {data/tradeoff1024/snr_5_polar2.csv};
\addplot[polar quaternary, only marks] table[col sep=comma, x=ks, y=rate] {data/tradeoff1024/snr_5_polar4.csv};

\nextgroupplot[
    xlabel={KS statistic},
    xmode=log,
    title={$\mathrm{SNR}=\SI{15}{\deci\bel}$}
]
\addplot[mutual information, domain=0.002:0.5, samples=2] {0.5*ln(1+10^(15/10))/ln(2)};
\addplot[joint] table[col sep=comma, x=ks, y=rate, meta=chunk_size] {data/tradeoff1024/snr_15_joint.csv};
\addplot[polar binary, only marks] table[col sep=comma, x=ks, y=rate] {data/tradeoff1024/snr_15_polar2.csv};
\addplot[polar quaternary, only marks] table[col sep=comma, x=ks, y=rate] {data/tradeoff1024/snr_15_polar4.csv};

\end{groupplot}

\node[anchor=north, inner sep=0pt, yshift=-3pt] at (current bounding box.south) {\pgfplotslegendfromname{tradeofflegend1024}};

\end{tikzpicture}
    \caption{Coding rate vs.\ KS statistic of the simulated one-dimensional noise $\tilde{Z} = \tilde{Y} - X$ against $\mc{N}(0, \sigma^2)$. Polar-coded (IS-P) and chunked (IS-C) importance sampling are evaluated at fixed SNRs, while the chunk size $B$ varies, $N=4096$ and $S=1024$.}\label{fig:tradeoff_plot_1024}
\end{figure*}
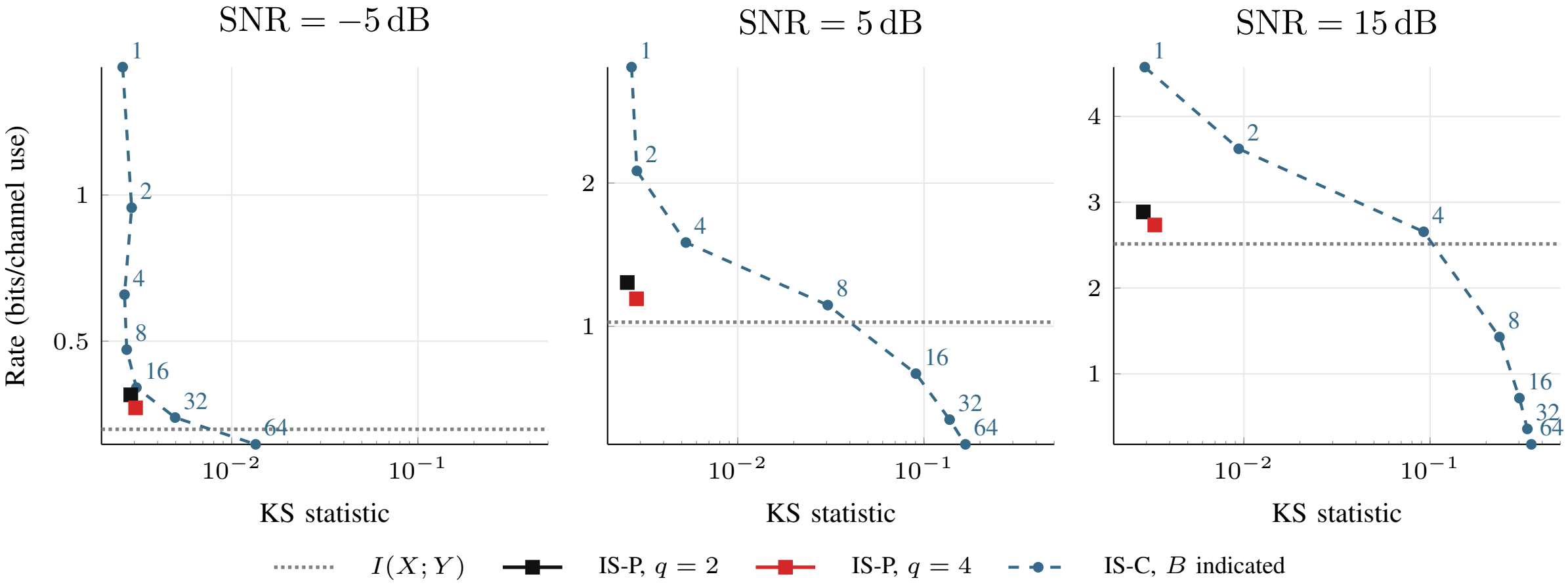

For completeness, we first write down the polarizing matrices used for the experiments in \cref{sec:experiments}.
The binary and 4-ary schemes use the following matrices, respectively, where $\alpha$ is a primitive element of $\mathbb{F}_4$:
\begin{IEEEeqnarray}{c}
    G_2 = \begin{bmatrix}
        1 & 0 \\ 1 & 1
    \end{bmatrix} \text{ and } G_4 = \begin{bmatrix}
        1 & 1 & 1 & 0 \\
        1 & \alpha & \alpha^2 & 0 \\
        1 & \alpha^2 & \alpha^4 & 0 \\
        1 & 1 & 1 & 1
    \end{bmatrix}.
\end{IEEEeqnarray}

In \cref{fig:tradeoff_plot_1024}, we additionally show the coding rate and KS statistic of the residual for polar-coded and chunked importance sampling at fixed SNRs, under the same conditions as \cref{sec:experiments}.
This provides a direct comparison of the rate-accuracy tradeoff between the schemes, evaluating chunked importance sampling at chunk sizes up to $B=64$.
At representative SNRs of $-5$, $5$ and $\SI{15}{\deci\bel}$, our method achieves a better tradeoff between the coordinate-wise fidelity of the simulated Gaussian noise and the rate.
The improvement is especially large at high and medium SNRs.

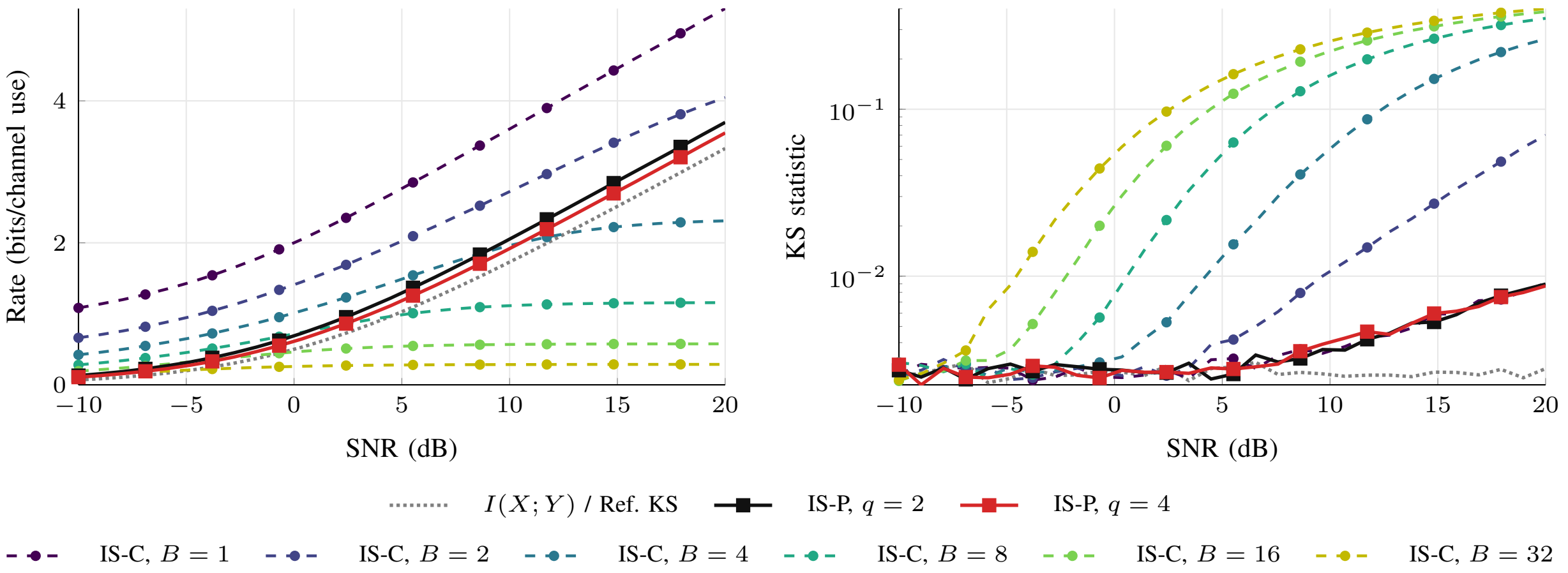
\begin{figure*}[t]
    \centering
    \begin{tikzpicture}
\definecolor{joint1}{HTML}{440154}
\definecolor{joint2}{HTML}{414487}
\definecolor{joint4}{HTML}{2A788E}
\definecolor{joint8}{HTML}{22A884}
\definecolor{joint16}{HTML}{7AD151}
\definecolor{joint32}{HTML}{C2B900}
\definecolor{polar2}{HTML}{111111}
\definecolor{polar4}{HTML}{D62728}

\pgfplotsset{
    main axis/.style={
        scale only axis,
        width=6.7cm,
        height=3.9cm,
        axis lines=left,
        axis line style={-},
        enlarge x limits=false,
        xmin=-10,
        xmax=20,
        xtick={-10,-5,0,5,10,15,20},
        tick label style={font=\fontsize{7}{8}\selectfont},
        label style={font=\fontsize{8}{9}\selectfont},
        tick align=inside,
        major tick length=2pt,
        minor tick length=1pt,
        grid=major,
        grid style={gray!18},
    },
    mutual information/.style={
        gray,
        densely dotted,
        line width=1pt,
        mark=none,
    },
    polar common/.style={
        solid,
        line width=1pt,
        mark=square*,
        mark size=1.6pt,
        mark repeat=3,
    },
    polar binary/.style={
        polar common,
        polar2,
    },
    polar quaternary/.style={
        polar common,
        polar4,
    },
    joint common/.style={
        dashed,
        line width=0.85pt,
        mark=*,
        mark size=1.1pt,
        mark repeat=3,
        mark options={solid}
    },
    joint B1/.style={joint common,joint1},
    joint B2/.style={joint common,joint2},
    joint B4/.style={joint common,joint4},
    joint B8/.style={joint common,joint8},
    joint B16/.style={joint common,joint16},
    joint B32/.style={joint common,joint32}
}

\begin{groupplot}[
    main axis,
    group style={group name=rateplots256, group size=2 by 1, horizontal sep=1.8cm}
]

\nextgroupplot[
    xlabel={SNR (dB)},
    ylabel={Rate (bits/channel use)},
    ymin=0,
    legend to name=legendtop256,
    legend columns=3,
    legend cell align=left,
    legend style={font=\fontsize{7}{8}\selectfont, inner sep=1pt, row sep=1pt, column sep=8pt, cells={anchor=west}, draw=none}
]

\addplot[mutual information, forget plot] table[x=snr,y=mut_info,col sep=comma] {data/gaussian256.csv};
\addplot[joint B1, forget plot] table[x=snr,y=rate_joint_B1,col sep=comma] {data/gaussian256.csv};
\addplot[joint B2, forget plot] table[x=snr,y=rate_joint_B2,col sep=comma] {data/gaussian256.csv};
\addplot[joint B4, forget plot] table[x=snr,y=rate_joint_B4,col sep=comma] {data/gaussian256.csv};
\addplot[joint B8, forget plot] table[x=snr,y=rate_joint_B8,col sep=comma] {data/gaussian256.csv};
\addplot[joint B16, forget plot] table[x=snr,y=rate_joint_B16,col sep=comma] {data/gaussian256.csv};
\addplot[joint B32, forget plot] table[x=snr,y=rate_joint_B32,col sep=comma] {data/gaussian256.csv};
\addplot[polar binary, forget plot] table[x=snr,y=rate_polar2,col sep=comma] {data/gaussian256.csv};
\addplot[polar quaternary, forget plot] table[x=snr,y=rate_polar4,col sep=comma] {data/gaussian256.csv};

\addlegendimage{mutual information}
\addlegendentry{$I(X;Y)$ / Ref.\ KS}
\addlegendimage{polar binary}
\addlegendentry{IS-P, $q=2$}
\addlegendimage{polar quaternary}
\addlegendentry{IS-P, $q=4$}

\nextgroupplot[
    xlabel={SNR (dB)},
    ylabel={KS statistic},
    ymode=log,
    legend to name=legendbottom256,
    legend columns=6,
    legend cell align=left,
    legend style={font=\fontsize{7}{8}\selectfont, inner sep=1pt, row sep=1pt, column sep=8pt, cells={anchor=west}, draw=none}
]

\addplot[mutual information, forget plot] table[x=snr,y=ref_ks_joint_B1,col sep=comma] {data/gaussian256.csv};
\addplot[joint B1, forget plot] table[x=snr,y=ks_joint_B1,col sep=comma] {data/gaussian256.csv};
\addplot[joint B2, forget plot] table[x=snr,y=ks_joint_B2,col sep=comma] {data/gaussian256.csv};
\addplot[joint B4, forget plot] table[x=snr,y=ks_joint_B4,col sep=comma] {data/gaussian256.csv};
\addplot[joint B8, forget plot] table[x=snr,y=ks_joint_B8,col sep=comma] {data/gaussian256.csv};
\addplot[joint B16, forget plot] table[x=snr,y=ks_joint_B16,col sep=comma] {data/gaussian256.csv};
\addplot[joint B32, forget plot] table[x=snr,y=ks_joint_B32,col sep=comma] {data/gaussian256.csv};
\addplot[polar binary, forget plot] table[x=snr,y=ks_polar2,col sep=comma] {data/gaussian256.csv};
\addplot[polar quaternary, forget plot] table[x=snr,y=ks_polar4,col sep=comma] {data/gaussian256.csv};

\addlegendimage{joint B1}
\addlegendentry{IS-C, $B=1$}
\addlegendimage{joint B2}
\addlegendentry{IS-C, $B=2$}
\addlegendimage{joint B4}
\addlegendentry{IS-C, $B=4$}
\addlegendimage{joint B8}
\addlegendentry{IS-C, $B=8$}
\addlegendimage{joint B16}
\addlegendentry{IS-C, $B=16$}
\addlegendimage{joint B32}
\addlegendentry{IS-C, $B=32$}

\end{groupplot}

\node[anchor=north, inner sep=0pt, yshift=-3pt] (legendtop256) at (current bounding box.south) {\pgfplotslegendfromname{legendtop256}};

\node[anchor=north, inner sep=0pt, yshift=-2pt] at (legendtop256.south) {\pgfplotslegendfromname{legendbottom256}};

\end{tikzpicture}
    \caption{Performance of polar-coded (IS-P) and chunked (IS-C) importance sampling with different orders $q$ and chunk sizes $B$, at $N=4096$ and $S=256$. \emph{Left:} Rate vs.\ SNR. \emph{Right:} KS statistic over 25 blocks.}\label{fig:coding_rate_256}
\end{figure*}

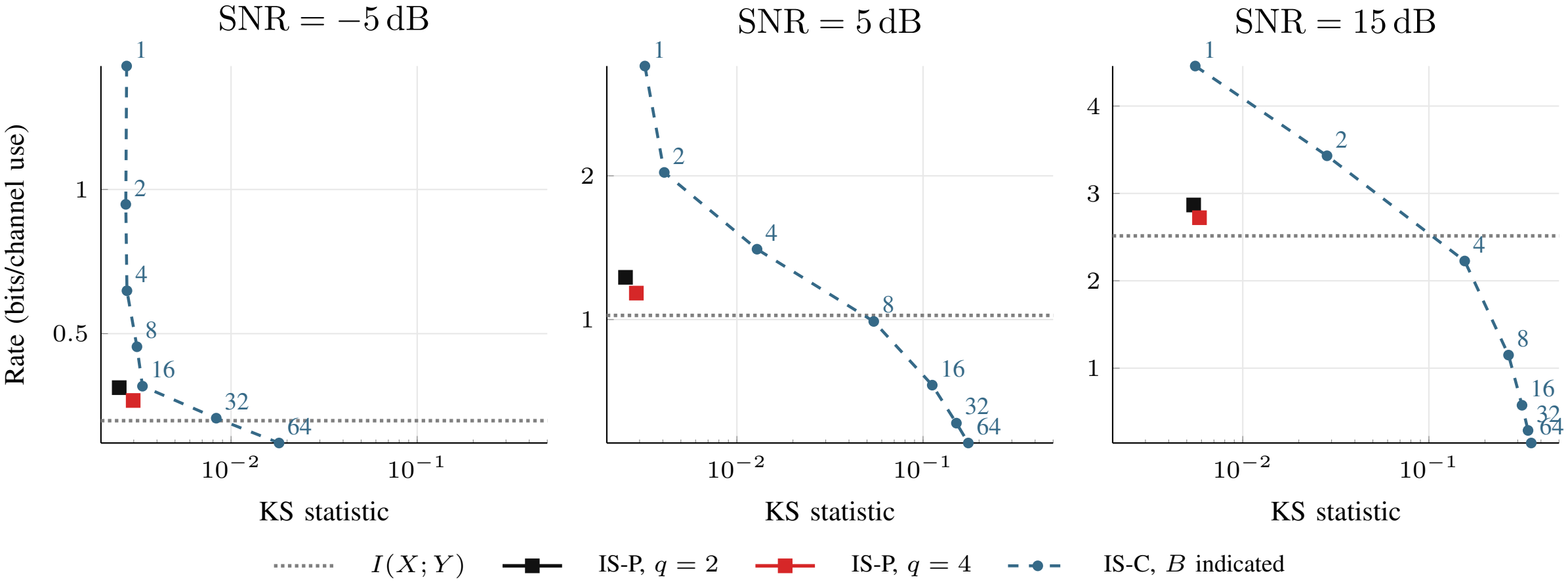
\begin{figure*}[t]
    \centering
    \begin{tikzpicture}
\definecolor{polar2}{HTML}{111111}
\definecolor{polar4}{HTML}{D62728}
\definecolor{jointblue}{HTML}{356987}

\pgfplotsset{
    main axis/.style={
        scale only axis,
        width=4.5cm,
        height=3.8cm,
        axis lines=left,
        axis line style={-},
        enlarge x limits=false,
        xmin=0.002, xmax=0.5,
        tick label style={font=\fontsize{7}{8}\selectfont},
        label style={font=\fontsize{8}{9}\selectfont},
        tick align=inside,
        major tick length=2pt,
        minor tick length=1pt,
        grid=major,
        grid style={gray!18},
    },
    polar binary/.style={
        solid,
        line width=1pt,
        mark=square*,
        mark size=1.6pt,
        polar2,
    },
    polar quaternary/.style={
        solid,
        line width=1pt,
        mark=square*,
        mark size=1.6pt,
        polar4,
    },
    joint/.style={
        dashed,
        line width=0.85pt,
        mark=*,
        mark size=1.1pt,
        mark options={solid},
        jointblue,
        nodes near coords,
        point meta=explicit symbolic,
        every node near coord/.append style={
            font=\scriptsize,
            anchor=south west,
            inner sep=2pt,
        },
    },
    mutual information/.style={
        gray,
        densely dotted,
        line width=1pt,
        mark=none,
    },
}

\begin{groupplot}[
    main axis,
    group style={group name=tradeoffplots256, group size=3 by 1, horizontal sep=0.6cm}
]

\nextgroupplot[
    xlabel={KS statistic},
    ylabel={Rate (bits/channel use)},
    xmode=log,
    legend to name=tradeofflegend256,
    legend columns=-1,
    legend cell align=left,
    legend style={font=\fontsize{7}{8}\selectfont, inner sep=1pt, row sep=1pt, column sep=8pt, cells={anchor=west}, draw=none},
    title={$\mathrm{SNR}=\SI{-5}{\deci\bel}$}
]
\addplot[mutual information, domain=0.002:0.5, samples=2, forget plot] {0.5*ln(1+10^(-5/10))/ln(2)};
\addplot[joint, forget plot] table[col sep=comma, x=ks, y=rate, meta=chunk_size] {data/tradeoff256/snr_-5_joint.csv};
\addplot[polar binary, only marks, forget plot] table[col sep=comma, x=ks, y=rate] {data/tradeoff256/snr_-5_polar2.csv};
\addplot[polar quaternary, only marks, forget plot] table[col sep=comma, x=ks, y=rate] {data/tradeoff256/snr_-5_polar4.csv};

\addlegendimage{mutual information}
\addlegendentry{$I(X;Y)$}
\addlegendimage{polar binary}
\addlegendentry{IS-P, $q=2$}
\addlegendimage{polar quaternary}
\addlegendentry{IS-P, $q=4$}
\addlegendimage{joint}
\addlegendentry{IS-C, $B$ indicated}

\nextgroupplot[
    xlabel={KS statistic},
    xmode=log,
    title={$\mathrm{SNR}=\SI{5}{\deci\bel}$}
]
\addplot[mutual information, domain=0.002:0.5, samples=2] {0.5*ln(1+10^(5/10))/ln(2)};
\addplot[joint] table[col sep=comma, x=ks, y=rate, meta=chunk_size] {data/tradeoff256/snr_5_joint.csv};
\addplot[polar binary, only marks] table[col sep=comma, x=ks, y=rate] {data/tradeoff256/snr_5_polar2.csv};
\addplot[polar quaternary, only marks] table[col sep=comma, x=ks, y=rate] {data/tradeoff256/snr_5_polar4.csv};

\nextgroupplot[
    xlabel={KS statistic},
    xmode=log,
    title={$\mathrm{SNR}=\SI{15}{\deci\bel}$}
]
\addplot[mutual information, domain=0.002:0.5, samples=2] {0.5*ln(1+10^(15/10))/ln(2)};
\addplot[joint] table[col sep=comma, x=ks, y=rate, meta=chunk_size] {data/tradeoff256/snr_15_joint.csv};
\addplot[polar binary, only marks] table[col sep=comma, x=ks, y=rate] {data/tradeoff256/snr_15_polar2.csv};
\addplot[polar quaternary, only marks] table[col sep=comma, x=ks, y=rate] {data/tradeoff256/snr_15_polar4.csv};

\end{groupplot}

\node[anchor=north, inner sep=0pt, yshift=-3pt] at (current bounding box.south) {\pgfplotslegendfromname{tradeofflegend256}};

\end{tikzpicture}
    \caption{Coding rate vs.\ KS statistic for polar-coded (IS-P) and chunked (IS-C) importance sampling, with $N=4096$, $S=256$ and varying $B$.}\label{fig:tradeoff_plot_256}
\end{figure*}

\Cref{fig:coding_rate_256,fig:tradeoff_plot_256} repeat the experiments under the same conditions and at the same blocklength, except the number of importance samples per coordinate or chunk is reduced to $S=256$.
Although accuracy suffers in the high-SNR regime across all schemes with this lower sample count, polar-coded importance sampling retains its comparative advantage.

\end{document}